\documentclass[aps,prl,reprint,nofootinbib,amsmath,amssymb,floatfix]{revtex4-2}

\usepackage[T1]{fontenc}
\usepackage{graphicx}
\usepackage[dvipsnames]{xcolor}
\usepackage[hidelinks]{hyperref}
\usepackage{orcidlink}
\usepackage{tikz}
\usepackage[normalem]{ulem}
\usetikzlibrary{arrows.meta}
\usepackage{bm}
\usepackage{mathrsfs}
\graphicspath{{./Figure/}{./plots/}}

\newcommand{\scri}{\mathscr{I}}

\newcommand{\MCt}[1]{{\color{cyan}#1}}

\usepackage{booktabs,mathtools}

\newcommand{\W}{\mathcal W}

\newcommand{\Rin}{\hat R_{\rm in}}
\newcommand{\Rup}{\hat R_{\rm up}}
\newcommand{\Rdown}{\hat R_{\rm down}}
\newcommand{\Rout}{\hat R_{\rm out}}
\newcommand{\ain}{\hat A_{\rm in}^{\rm inc}}
\newcommand{\ainR}{\hat A_{\rm in}^{\rm ref}}
\newcommand{\aupR}{\hat A_{\rm up}^{\rm ref}}

\begin{document}
  
\title{Towards a Non-Linear Black Hole Ringdown}

\author{Junquan Su \orcidlink{0009-0008-1901-533X}}
%\email{sujq25@mails.tsinghua.edu.cn}
\affiliation{Department of Astronomy, Tsinghua University, Beijing 100084, China}
\author{Neev Khera \orcidlink{0000-0003-3515-2859}}
%\email{nkhera@tsinghua.edu.cn}
\affiliation{Department of Astronomy, Tsinghua University, Beijing 100084, China}
\author{Abhishek Chowdhuri \orcidlink{0000-0003-4474-790X}}
%\email{chowdhuria@tsinghua.edu.cn}
\affiliation{Department of Astronomy, Tsinghua University, Beijing 100084, China}
\author{Marc Casals \orcidlink{0000-0002-8914-4072}}
%\email{marc.casals@ucd.ie}
\affiliation{Institut f\"ur Theoretische Physik, Universit\"at Leipzig, Br\"uderstra{\ss}e 16, 04103 Leipzig, Germany}
\affiliation{School of Mathematics and Statistics, University College Dublin, Belfield, Dublin 4, D04 V1W8, Ireland}
\affiliation{Scoil na Matamaitice agus na Staitistic\'i, An Col\'aiste Ollscoile, Baile \'Atha Cliath,  D04 N2E5, Ireland}
\affiliation{Centro Brasileiro de Pesquisas F\'isicas (CBPF), Rio de Janeiro, CEP 22290-180, Brazil}
\author{Huan Yang \orcidlink{0000-0002-9965-3030}}
\email{hyangdoa@tsinghua.edu.cn}
\affiliation{Department of Astronomy, Tsinghua University, Beijing 100084, China}

\begin{abstract}
We propose a Green function-based framework to decompose and assemble generic ringdown signals after black hole mergers, order by order in perturbation theory. This includes 
the dynamically-excited quasinormal modes, direct part and tail at linear order, and nonlinear signals generated by their cross couplings at the second and third perturbation orders. We illustrate this proposal by explicitly computing ringdown signals from a Gaussian distributed matter source plunging into a Schwarzschild black hole. 
%\MC{Quadratic dynamic quasinormal modes", "quadratic direct parts" and "dynamic cubic quasinormal modes" indicate a decomposition in the response, namely, either in the poles of the {\it full} source (in the case of quadratic\&cubic QNMs) or in the direct part of the GF used for calculating the response given the {\it full} source (in the case of quadratic direct parts). However, at quadratic and cubic orders, we do not do the decomposition at the level of calculation of the response; we instead do it at the level of the GF in the calculation of the {\it source}, which we then evolve using the {\it full} GF in order to get the corresponding response} 
At second order, quadratic dynamic quasinormal modes, quadratic direct parts and mode-direct part coupling signals are obtained. At third order, dynamic cubic quasinormal modes and other cross coupling signals are also computed. This paves the way towards the construction of a nonlinear ringdown waveform beyond black hole spectroscopy.
\end{abstract}

\maketitle

\paragraph{\textbf{Introduction.---}}
%\MC{For a letter, it's perhaps worth a starting sentence to introduce the concept of `ringdown waveform' and say we're within the setting of black hole inspirals and GW detection}
The last stage of binary black hole coalescence is the ringdown, where a perturbed black hole settles to a Kerr spacetime. Within the ringdown stage,
black-hole spectroscopy has been a powerful program for probing black-hole spacetimes, supported by substantial theoretical and observational progress \cite{Berti:2025hly}. In its conventional formulation, it assumes that, over a suitable interval, the ringdown waveform is dominated by freely decaying linear quasinormal modes (QNMs). Their frequencies and damping times probe the background geometry, while their excitation amplitudes and phases carry information about the perturbing source \cite{BertiReview,Kamaretsos2012Memory,Cheung:2023vki}. At early ringdown times, however, dynamical mode excitation \cite{DeAmicis:2025xuh,deamicis2026dynamicalquasinormalmodeexcitation,su2026gravitationalwavesgreensfunction}, the prompt (direct part) response \cite{Oshita:2025qmn,Su2026,ma2026promptresponseplungingsources,su2026gravitationalwavesgreensfunction,Miao:2026rie}, and nonlinear contributions \cite{NakanoIoka,Cheung:2022rbm,Mitman:2022qdl,Ma:2024qcv,Bourg:2025lpd,Khera:2024bjs,Khera:2026lna,Khera:2026rxn,Bourg:2026clj,Zlochower2003ModeCoupling,Sberna:2021eui,May2024Absorption,Bourg:2024jme,PhysRevD.110.104048,Bucciotti_2024} can become significant. Extending ringdown models toward the merger peak~\cite{kuntz2026starttimeringdown} therefore requires a systematic treatment of these modal, nonmodal, and nonlinear contributions, going beyond conventional black-hole spectroscopy.

Achieving this goal requires quantitative models of the different contributions to ringdown, several of which remain poorly understood. Even with such models in hand, disentangling overlapping signal components and inferring their parameters remain challenging. Recent approaches \cite{PhysRevD.106.084036,Lu2025RationalFilters}, including inspiral-informed analyses \cite{Wang:2026rev,Guo2026Premerger} and weighted least-squares fitting \cite{Wang:2026rev}, offer promising avenues, but how best to extract the full information content of ringdown remains an open question. Nevertheless, once the theoretical and data analysis tools are ready, it will be scientifically rewarding to identify and detect various kinds of ringdown signals beyond free linear modes, as they likely encode unique information about the spacetime, nonlinear aspects of gravity, and the source configuration and dynamics. 
%Addressing these challenges could reveal information about spacetime geometry, gravitational dynamics, and the perturbing source beyond that available from freely decaying linear modes.

Improving detector sensitivity is already bringing this prospect within reach. Events such as GW250114 have enabled the detection of multiple linear modes \cite{LIGOScientific:2025rid,LIGOScientific:2025wao} and yielded evidence for quadratic modes \cite{YangShiHu2025GW250114,Wang:2026rev}. With future third-generation ground-based detectors and space-based observations \cite{TianqinWhitePages,Lisawhitepages} of massive black-hole mergers, ringdown signal-to-noise ratios may exceed $10^2$ or even $10^3$. Such observations would make the modeling and measurement of ringdown beyond linear QNMs an increasingly important avenue for testing gravity and studying black-hole astrophysics.

In this Letter, we propose a Green function framework for classifying and assembling generic ringdown signals order by order in perturbation theory. At linear order, the gravitational response decomposes into a prompt (direct) contribution, a QNM sum and a tail contribution~\cite{Leaver1986Spectral,Su2026}. At higher orders, these components couple throughout spacetime, generating nonlinear responses alongside contributions from higher-order matter sources. We illustrate the framework through first-, second-, and third-order calculations in a toy model consisting of a Gaussian matter distribution that mimics a particle plunging from the innermost stable circular orbit of a Schwarzschild black hole. Applications to more realistic merger scenarios could clarify how the different response components and their nonlinear couplings shape post-merger gravitational radiation, extending our understanding of ringdown beyond conventional black-hole spectroscopy.

We use geometrized units $G=c=1$ and Schwarzschild coordinates $(t,r,\theta,\phi)$ for a nonrotating black hole of mass $M$.
We define $f(r)=1-2M/r$ and fix the tortoise radial coordinate by $x=r+2M\ln\!\left(r/(2M)-1\right)$.

\begin{figure*}[t]
    \centering
    \includegraphics[width=0.95\textwidth]{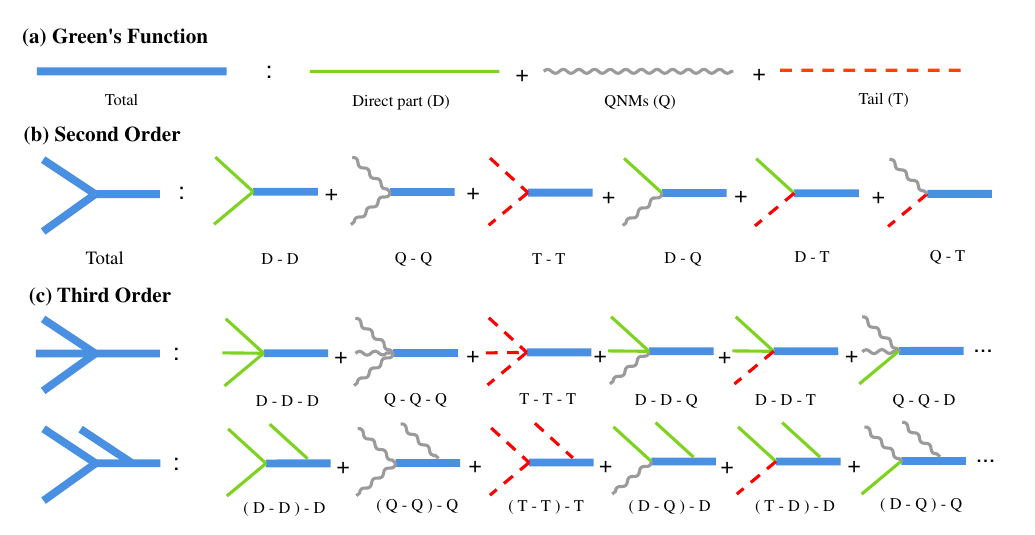}
    \caption{Schematic organization of the perturbative response.
    (a) Blue, green solid,  gray wavy, and red dashed lines
    denote the total response, direct part, quasinormal-mode (QNM)
    contribution, and tail, respectively.
    (b) The six distinct quadratic pairings of first-order response
    components. Each quadratic source is propagated with the full
    retarded Green's function, represented by the outgoing blue line.
    (c) Representative third-order couplings. Top row in (c) (pure cubic): three first-order contributions meeting at
    a single junction, from
    \(-G^{(3)}_{\mu\nu}[h^{(1)},h^{(1)},h^{(1)}]\).
    Bottom row  in (c) (mixed): a first-order contribution coupling to a
    second-order one, from \(-2G^{(2)}_{\mu\nu}[h^{(1)},h^{(2)}]\);
    here, \((b_1\text{-}b_2)\text{-}b_3\), with $b_1,b_2,b_3\in\{D,Q,T\}$, denotes $h^{(2)}$
    sourced by the first-order channel pair  \(b_1,b_2\), coupled to $h^{(1)}_{b_3}$.
    %the     channel \(c\) in $h^{(1)}$}. 
    Junctions denote
    nonlinear interactions; numerical coupling weights are not shown.}
    \label{fig:perturbative-framework}
\end{figure*}

%\vspace{0.2cm}

\paragraph{\textbf{Perturbative framework.---}}
We expand the metric $g$ and matter stress tensor $T$ about those of a vacuum black-hole background $g_{\mu\nu}^{(0)}$ as
\begin{align}\label{eq:exp g}
 g_{\mu\nu}
 =g_{\mu\nu}^{(0)}
   +\sum_{k\geq1}\eta^k h_{\mu\nu}^{(k)}, \qquad
 T_{\mu\nu}
 =\sum_{k\geq1}\eta^k T_{\mu\nu}^{(k)},
\end{align}
where $\eta=m_p/M\ll1$ is the mass ratio and
$m_p$ is the mass of the orbiting small object. Let $G_{\mu\nu}^{(p)}[h_1,\ldots,h_p]$ denote the symmetric $p$-linear Taylor coefficient of the Einstein tensor about $g_{\mu\nu}^{(0)}$, including the Taylor factor $1/p!$.
In particular, $G_{\mu\nu}^{(1)}$ is the linearized Einstein operator. At total perturbative order $k$, the field equation can be written as
\begin{align}
 G_{\mu\nu}^{(1)}[h^{(k)}]
 &=8\pi T_{\mu\nu}^{(k)}
 \nonumber\\
 &\quad-
 \sum_{p=2}^{k}
 \sum_{\substack{n_1+\cdots+n_p=k\\ n_i\geq1}}
 G_{\mu\nu}^{(p)}
 [h^{(n_1)},\ldots,h^{(n_p)}].
 \label{eq:Perturbative_Einstein_Field_Equation}
\end{align}
The inner sum runs over ordered tuples of positive integers. Thus, the same linearized operator acts on the unknown metric perturbation at every order, while nonlinear combinations of lower-order fields enter as an effective source.

For a Schwarzschild background, the odd- and even-parity master variables $\Psi_R^{(k)}$ and $\Psi_Z^{(k)}$ with $\ell\geq2$ satisfy~\cite{ReggeWheelerEqn,ZerilliEqn}
\begin{equation}
  \mathcal W^R_\ell\Psi_R^{(k)}=S_R^{(k)},
  \qquad
  \mathcal W^Z_\ell\Psi_Z^{(k)}=S_Z^{(k)},
  \label{eq:RWZequation}
\end{equation}
where $\mathcal W^{R/Z}_\ell$ are the background Regge--Wheeler/Zerilli wave operators, and $S_{R/Z}^{(k)}$ are the corresponding scalar sources constructed from the tensor-harmonic projections of the order-$k$ effective source.

The retarded Green function of the linear perturbation operator in Eq.~\eqref{eq:RWZequation} can be decomposed, through contour deformation of the Fourier-frequency integral, into direct (prompt)
\cite{Su2026,su2026gravitationalwavesgreensfunction},
QNM-pole \cite{Leaver1986Spectral}, and branch-cut tail
\cite{PhysRevD.88.044022,PhysRevD.92.124055,casals2026highordergravitationallatetimetails}
contributions, as schematically illustrated in
Fig.~\ref{fig:perturbative-framework}(a).  The QNM poles yield individual damped oscillations, while the branch-cut tail produces, in particular, power-law
decay at late times~\cite{PhysRevD.5.2419}. The representation of the direct
part depends on the source and observer positions.
In Schwarzschild spacetime, when both have positive
tortoise coordinates $x$, this contribution can be expressed
through branch-cut integrals, yielding the
\emph{branch-cut direct part}~\cite{Su2026}.
When both have negative tortoise coordinates, we obtain the \emph{Matsubara direct part}, derived in Sec.~\ref{subsec:sm-gf-decomposition} of the Supplemental Material (SM).
This contribution includes residues from Matsubara-pole sequences on the imaginary frequency axis, with uniform spacing given by the event-horizon surface gravity $\kappa=1/(4M)$.
\footnote{These Matsubara modes should be distinguished
from those discussed in Ref.~\cite{BenjaminBeyondQNM},
where the prompt response is studied in
Schwarzschild--de Sitter spacetime, with both the source
and observer on the cosmological-horizon side of the
potential barrier. Their Matsubara frequencies are set
by the cosmological-horizon surface gravity, whereas
the asymptotically flat Schwarzschild spacetime considered here has no cosmological horizon.}

In this formulation, the same background linear operator governs all perturbative orders, while lower-order couplings and matter terms enter the effective sources. The source-driven response at each order is obtained by convolution with the retarded Green function. 
Therefore, decomposing this Green function provides a common framework for organizing the contributions to nonlinear radiation.

At first order, the retarded Green function determines the master variable satisfying Eq.~\eqref{eq:RWZequation}, together with its decomposition into direct, QNM, and tail contributions, as described in Eqs.~(17) and (19) of Ref.~\cite{ma2026promptresponseplungingsources}.
Following a standard metric-reconstruction procedure~\cite{MartelPoisson}, we obtain
$
  h^{(1)}=h_{\rm dir}^{(1)}+h_{\rm QNM}^{(1)}+h_{\rm tail}^{(1)},
$
where tensor indices are suppressed.

At second order, the effective source contains the quadratic geometric contribution $-G_{\mu\nu}^{(2)}[h^{(1)},h^{(1)}]$ and the matter contribution $8\pi T_{\mu\nu}^{(2)}$. Decomposing the reconstructed first-order metric into its direct, QNM, and tail parts generates the quadratic coupling channels shown in Fig.~\ref{fig:perturbative-framework}(b). The coefficient $T_{\mu\nu}^{(2)}$ includes changes in the leading-order stress tensor induced by $h^{(1)}$, together with corrections to the mass density distribution and four-velocity.

At third order, the effective source contains the pure cubic geometric contribution $-G_{\mu\nu}^{(3)}[h^{(1)},h^{(1)},h^{(1)}]$, the mixing between the first- and second-order metrics $-2G_{\mu\nu}^{(2)}[h^{(1)},h^{(2)}]$, and the matter contribution $8\pi T_{\mu\nu}^{(3)}$. The two geometric contributions correspond, respectively, to the pure cubic and mixed couplings shown in Fig.~\ref{fig:perturbative-framework}(c). Resolving these second- and third-order couplings allows us to examine how direct, QNM, and tail responses combine to produce nonlinear ringdown, beyond a description based solely on QNM frequencies in black-hole spectroscopy.

\paragraph{\textbf{A demonstrative calculation.---}}

Our aim is to investigate how the coupling channels illustrated in Fig.~\ref{fig:perturbative-framework} contribute to nonlinear ringdown.
For this purpose, we compute second- and third-order even-parity waveforms on a Schwarzschild background and separate the contributions from selected couplings among lower-order metric perturbations.
For computational efficiency, we evaluate the retarded Green function using a characteristic method~\cite{Jonsson_2020,O_Toole_2021} and isolate the direct part contribution by restricting the source-time integration to the interval specified by the contour decomposition (see Sec.\ref{subsec:sm-gf-decomposition} of the SM). This yields the same direct response as evaluating the corresponding contour integrals.
We use a prescribed Gaussian mass distribution to model a particle plunging from the innermost stable circular orbit (ISCO), without enforcing strict stress-energy conservation or including self-force feedback.
This smooth source allows us to set aside the regularization of point-particle singularities and focus on demonstrating the decomposition.

Following Eqs.~(19a) and (19b) of Ref.~\cite{ma2026promptresponseplungingsources}, we convolve the prescribed first-order source with the retarded Green function over the respective integration domains to obtain the direct response $\Psi_D^{(1)}$ and the combined QNM sum and we have a separate tail response $\Psi_Q^{(1)}$.
As the integration domain changes with observation time, the source history contributing to QNM excitation changes, producing time-dependent excitation amplitudes at fixed background QNM frequencies. Assuming the tail is negligible, as suggested by Fig.~6 of that reference, we interpret $\Psi_Q^{(1)}$ as this \emph{dynamical QNM response}.
The complete first-order retarded response $\Psi^{(1)}$ follows from Eq.~(17) of the same reference and satisfies $\Psi^{(1)}=\Psi_D^{(1)}+\Psi_Q^{(1)}$.
Using the standard Zerilli metric reconstruction procedure described in Ref.~\cite{MartelPoisson}, we obtain the total metric perturbation $h^{(1)}$ and its components $h_D^{(1)}$ and $h_Q^{(1)}$ in Regge--Wheeler gauge, with $h^{(1)}=h_D^{(1)}+h_Q^{(1)}$.

Using the symmetric bilinear form of the quadratic Einstein tensor, we write various contributions to the geometric second-order source as
\begin{align}
 F_{DD}&\MCt{:}=-G^{(2)}[h_D^{(1)},h_D^{(1)}],\\
 F_{QQ}&\MCt{:}=-G^{(2)}[h_Q^{(1)},h_Q^{(1)}],\\
 F_{DQ}&\MCt{:}=-2G^{(2)}[h_D^{(1)},h_Q^{(1)}].
 \label{eq:prl-sources}
\end{align}
The $DQ$ channel combines $-G^{(2)}[h_D^{(1)},h_Q^{(1)}]$ and $-G^{(2)}[h_Q^{(1)},h_D^{(1)}]$. These two contributions are equal because $G^{(2)}$ is symmetric in its arguments, giving the factor of two in $F_{DQ}$.
The fourth source, labeled $\mathrm M$, arises from the metric dependence of the prescribed stress-energy tensor at fixed density profile and trajectory. The nonlinear waveforms from these mechanisms are then calculated from the Zerilli equation. There are many subtleties in the calculation. The convolution integral of the Green's function with the geometric source $-G^{(2)}[h^{(1)},h^{(1)}]$ diverges at large radius and therefore requires additional regularization~\cite{NakanoIoka}.
In addition, to obtain the observable waveform, we also perform a gauge transformation~\cite{Bruni_1997} to a gauge satisfying appropriate asymptotic conditions~\cite{Handmer_2016,Flanagan_2017}. These technical details are discussed in the SM.

\begin{figure}[h]
   \centering
   \includegraphics[width=\columnwidth]{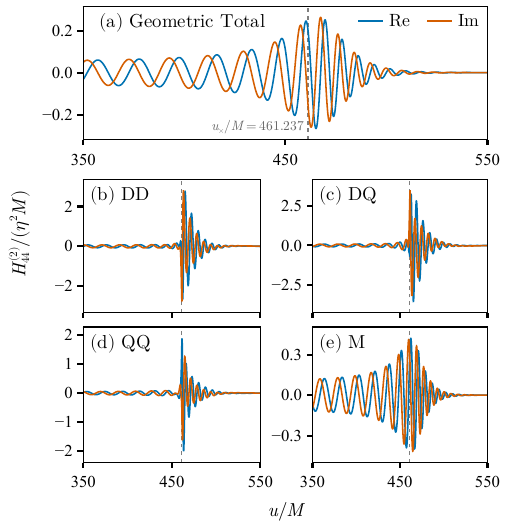}
\caption{Real (blue) and imaginary (orange) parts of the normalized second-order strain $H_{44}^{(2)}/(\eta^2 M)$ for an ISCO plunge with circular-orbit initial data.
          Panels (b)--(d) show the $DD$, $DQ$, and $QQ$ contributions from the even-parity $(2,2)\times(2,2)\to(4,4)$ coupling; their complex strains sum to the geometric total in panel (a).
          The $DQ$ channel includes both $DQ$ and $QD$ orderings.
          Panel (e) shows the separate matter contribution $\mathrm M$, obtained from the $(4,4)$ projection of the metric-dependent correction to the full prescribed Gaussian stress-energy tensor at fixed density profile and trajectory. The dashed lines, also shown in Fig.~\ref{fig:cubic_order_waveform}, mark when the source center crosses $r_*=0$.}
   \label{fig:second_order_waveform}
\end{figure}

We also calculate the third-order radiation in the spherical-harmonic mode
$(\ell,m)=(6,6)$, generated by pure cubic and mixed metric couplings.
The pure cubic source
$-G_{\mu\nu}^{(3)}[h^{(1)},h^{(1)},h^{(1)}]$
produces the coupling
$(2,2)\times(2,2)\times(2,2)\to(6,6)$,
where $\times$ separates the input mode labels and the arrow identifies
the output mode.
The mixed source
$-2G_{\mu\nu}^{(2)}[h^{(1)},h^{(2)}]$
produces $(2,2)\times(4,4)\to(6,6)$, with the second-order $(4,4)$ field
reconstructed from the quadratic Einstein source.
Decomposing the first-order inputs into $D$ and $Q$ gives four pure cubic
contributions $H_{66,j}^{(3),\mathrm{cub}}$, with
$j\in\{DDD,DDQ,DQQ,QQQ\}$, and six mixed contributions $H_{66,X(YZ)}^{(3),\mathrm{mix}}$.
Here $X\in\{D,Q\}$ identifies the first-order field and $YZ\in\{DD,DQ,QQ\}$ the second-order field; $DQ$ includes both quadratic cross terms.
Since $G^{(3)}$ is totally symmetric, input order does not define a separate cubic
channel, and the pure cubic $DDQ$ and $DQQ$ contributions each include the sum of three equal terms.

\begin{figure}[h]
    \centering
    \includegraphics[width=\columnwidth]{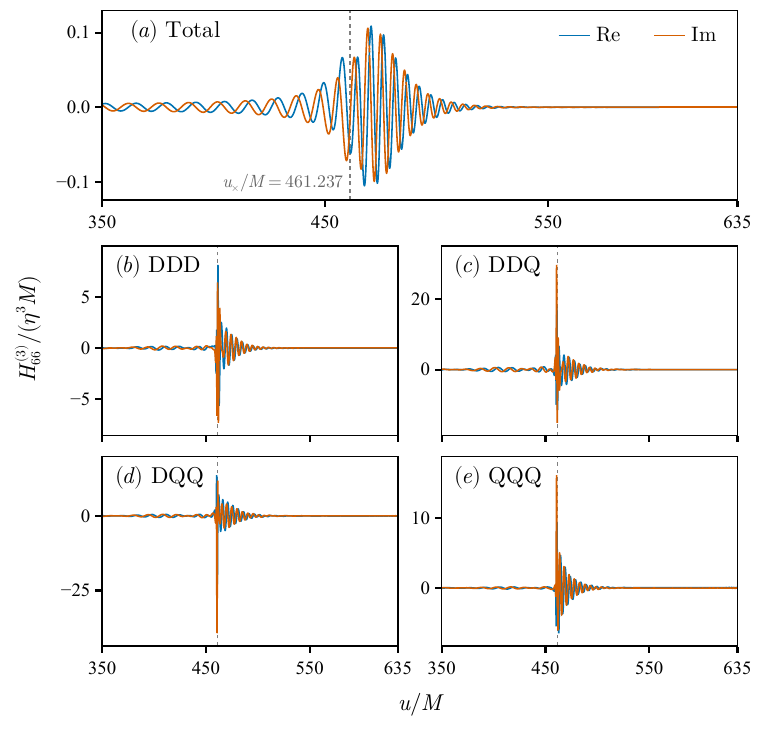}
    \caption{
    Real (blue) and imaginary (orange) parts of the normalized third-order strain $H_{66}^{(3)}/(\eta^3 M)$ for an ISCO plunge.
    The waveform combines the responses to the pure cubic source $-G^{(3)}[h^{(1)},h^{(1)},h^{(1)}]$ and the mixed source $-2G^{(2)}[h^{(1)},h^{(2)}]$, arising from the $(2,2)\times(2,2)\times(2,2)\to(6,6)$ and $(2,2)\times(4,4)\to(6,6)$ couplings, respectively.
    Panel (a) shows the independently computed total geometric response.
    Panels (b)--(e) show the $DDD$, $DDQ$, $DQQ$, and $QQQ$ contributions, classified by their three underlying first-order input legs.
    Each group includes the corresponding cubic and mixed contributions, with all relevant permutations included.
    }
    \label{fig:cubic_order_waveform}
\end{figure}

Figure~\ref{fig:second_order_waveform} shows the rescaled second-order $(4,4)$ strain $H_{44}^{(2)}/(\eta^2 M)$ for the prescribed ISCO plunge. Panel (a) shows the total geometric response generated by $-G^{(2)}[h^{(1)},h^{(1)}]$, while panels (b)--(d) show the $DD$, $DQ$, and $QQ$ contributions, whose complex strain amplitudes sum to panel (a). Panel (e) shows the separate matter contribution $\mathrm M$, arising from the metric dependence of the prescribed stress-energy tensor at fixed density profile and trajectory; this contribution is not included in panel (a). The total geometric waveform is oscillatory during the early source-driven stage and develops damped oscillations following the plunge. This evolution reflects both the time-dependent quadratic forcing inherited from the first-order perturbation and the retarded response of the Zerilli equation.

The individual channels also exhibit oscillatory responses, with pronounced transients following the retarded time associated with the source center crossing $x=0$, beyond which a point source no longer contributes to the direct response at future null infinity.
Although individual channel contributions remain relatively large after this crossing, they largely cancel in their coherent sum, producing the smaller, decaying response in panel (a).
The late-time total therefore depends on the relative phases as well as the amplitudes of the channels.
A small total waveform does not imply that the individual nonlinear couplings are weak, but it does imply that further regularization or regrouping may be designed to deal with the cancelation of large bursts.

Fig.~\ref{fig:cubic_order_waveform} shows the third-order geometric strain
$H_{66}^{(3)}/(\eta^3 M)$, obtained by adding the pure cubic and mixed responses defined above.
%%%
Panel (a) shows the total response, while panels (b)--(e) show the $DDD$, $DDQ$, $DQQ$, and $QQQ$ contributions, respectively.
These groups are classified by their three underlying first-order input legs and include the corresponding pure cubic and mixed couplings illustrated in Fig.~\ref{fig:perturbative-framework}, with all relevant permutations included.
The matter contributions at third order require a complicated treatment involving particle regularization and self-force calculations, which is beyond the scope of this Letter.
As at second order, the third order waveform exhibits early oscillations driven by the lower-order fields, followed by a damped late-time response.
Relative to its peak amplitude, the early-time third-order signal is weaker than its second-order counterpart.
Cancellation among the channel contributions is also more pronounced than at second order, with relatively large individual responses combining to produce a much smaller total waveform.

%\begin{figure}[h]
%    \centering
%    \includegraphics[width=\columnwidth]%{Figure/third_order_111.pdf}
%    \caption{Real (blue) and imaginary (orange) parts of the normalized third-order strain $H_{66}^{(3)}/(\eta^3 M)$ for an ISCO plunge with circular initial data. The cubic source $-G_{\mu\nu}^{(3)}[h^{(1)},h^{(1)},h^{(1)}]$ couples three first-order $(2,2)$ modes to the $(6,6)$ mode. The top panel shows the independently computed total cubic response. The lower panels show the four source channels, with DDQ and DQQ each including all three permutations.}
%    \label{fig:cubic_order_waveform}
%\end{figure}

%\begin{figure}[h]
%    \centering
%    \includegraphics[width=\columnwidth]%{Figure/third_order_21.pdf}
%    \caption{Real (blue) and imaginary (orange) parts of the normalized third-order strain $H_{66}^{(3)}/(\eta^3 M)$ for an ISCO plunge with circular initial data. The mixed source $-2G_{\mu\nu}^{(2)}[h^{(1)},h^{(2)}]$ couples the first-order $(2,2)$ mode to the second-order $(4,4)$ mode to produce the $(6,6)$ mode. The intermediate $(4,4)$ mode is generated by the $(2,2)\times(2,2)$ coupling. The top panel shows the independently computed total mixed response. The lower panels show the six source channels, with DQ denoting the sum of DQ and QD in the second-order field.}
%    \label{fig:cascade_order_waveform}
%\end{figure}

% Requires \usepackage[normalem]{ulem} and \usepackage{xcolor}

% Requires \usepackage[normalem]{ulem} and \usepackage{xcolor}

\paragraph{\textbf{Conclusion.---}}
In this Letter, we have presented a theoretical framework for describing nonlinear ringdown through couplings among the modal and non-modal contributions to the retarded Green function.
We have also carried out the first numerical study of second- and third-order couplings among these components using a simplified ISCO-plunge model.
A future self-consistent extension to small-mass-ratio binaries would require replacing the prescribed Gaussian mass distribution with a small-body description incorporating self-force corrections and compatible initial data and orbital history~\cite{Pound2010SelfConsistent,Pound2015GaugeMotion,musaeus2026pointparticlesgeneralrelativity,Kuchler2026MergerRingdown,Bourg2026Dissection}.

For a nonspinning point particle of constant mass, expanding the trajectory as $z^\mu=z_0^\mu+\eta z_1^\mu+\eta^2z_2^\mu+\cdots$ about a background geodesic would introduce the first-order displacement $z_1^\mu$, including its self-force-induced part, into $T_{\mu\nu}^{(2)}$~\cite{Pound2010SelfConsistent}.
At third order, the formal coefficient $T_{\mu\nu}^{(3)}$ would contain terms linear in $h^{(2)}$ and $z_2^\mu$, quadratic in $h^{(1)}$ and $z_1^\mu$, and mixed in $h^{(1)}$ and $z_1^\mu$.
The orbital terms describe changes in the particle's four-velocity and the position of its delta-function source.
Over long evolutions, the effects of even a perturbatively small self-force can accumulate and invalidate a truncated trajectory expansion about a fixed geodesic.
A self-consistent evolution would address this limitation by coupling the evolving worldline to the metric perturbations, whose regular part determines the self-force, while maintaining stress-energy conservation at the considered perturbative orders~\cite{Pound2010SelfConsistent,Pound2015GaugeMotion}.

A point-particle description introduces singularities: the stress tensor contains Dirac delta distributions, and nonlinear products of the metric perturbations are singular at the particle.
Consistent regularization is needed both to define these contributions to the field equations and to obtain the regular field that determines the self-force~\cite{musaeus2026pointparticlesgeneralrelativity}.
At each perturbative order, the response to the resulting effective source would then be calculated using the background retarded Green function.

Extending this program to Kerr can build on recent work on linear Kerr Green functions and radiative kernels~\cite{su2026gravitationalwavesgreensfunction}.
That work develops a decomposition analogous to the Schwarzschild case~\cite{Su2026}, while identifying additional subtleties involving angular branch cuts in individual spheroidal $(\ell,m)$ contributions and nonuniform convergence near causal fronts.

Integrating these ingredients with higher-order source construction and metric reconstruction within the causal Green-function framework would enable a systematic study of the channels in Fig.~\ref{fig:perturbative-framework} at successive perturbative orders, analogous to the organization of calculations into interaction channels in perturbative particle physics.
Determining how these channels combine to shape the total gravitational-wave signal would connect black-hole spectra with nonlinear ringdown dynamics.
Physical predictions would follow from the consistently reconstructed waveform.
Systematic studies guided by this roadmap would advance nonlinear ringdown waveform modeling beyond conventional black-hole spectroscopy.

\acknowledgments

\vspace{0.2cm}
\textit{Acknowledgments}---HY is supported by the Natural Science Foundation
of China (Grant 12573048). NK is supported by the Shuimu
fellowship of Tsinghua University. AC is funded by Beijing Natural Science Foundation (BNSF) International Scientists Project (Grant No. IS25033) and also from a postdoctoral fellowship (Grant
No. 202504) through the Department of Astronomy, Tsinghua University.
We used Large Language Models for assistance with code. The authors reviewed and verified the results.

\bibliography{references}

% Combined reading version: ordinary REVTeX source inclusion.
\clearpage
\setcounter{section}{0}
\setcounter{subsection}{0}
\setcounter{equation}{0}
\setcounter{figure}{0}
\setcounter{table}{0}
\setcounter{secnumdepth}{3}
\renewcommand{\thesection}{S\arabic{section}}
\renewcommand{\thesubsection}{\thesection.\Alph{subsection}}
\makeatletter
\def\p@subsection{}
\makeatother
\renewcommand{\theequation}{S\arabic{equation}}
\renewcommand{\thefigure}{S\arabic{figure}}
\renewcommand{\thetable}{S\arabic{table}}
\renewcommand{\theHsection}{supp.\arabic{section}}
\renewcommand{\theHequation}{supp.\arabic{equation}}
\renewcommand{\theHfigure}{supp.\arabic{figure}}
\renewcommand{\theHtable}{supp.\arabic{table}}
\onecolumngrid
\begin{center}
\large\bfseries Supplemental Material for\\
Towards a Non-Linear Black Hole Ringdown
\end{center}
\twocolumngrid
\renewcommand{\scri}{\mathscr I^+}

\begin{figure*}[t]
    \centering
    \includegraphics[width=\textwidth]{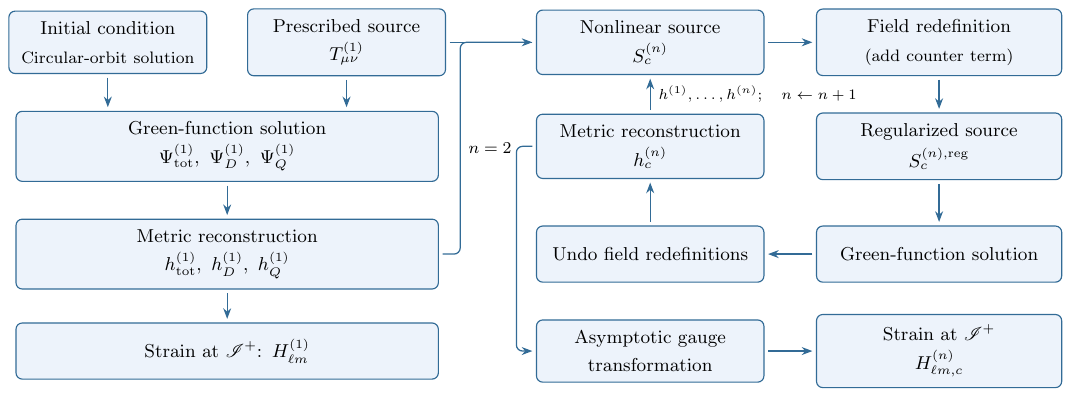}
 \caption{Calculation of the strain and its nonlinear coupling channels.
$\Psi$, $h$, $S$, and $H$ denote the first-order Zerilli field,
the metric perturbation, the wave-equation source, and the strain
amplitude, respectively.
The superscript $(n)$ denotes perturbative order
($n=2,3$ on the right), and $c$ labels a source channel
or the independently computed total.
$D$ and $Q$ denote the direct and QNM contributions,
respectively, with the tail neglected.
``reg'' denotes regularization, and $\mathscr I^+$ denotes
future null infinity.
The loop supplies the reconstructed lower-order metrics
for the next-order sources.}
    \label{fig:calculation-flowchart}
\end{figure*}

This Supplemental Material describes the calculation of the first-,
second-, and third-order waveforms and their contributions associated
with the direct part ($D$) and QNM sum ($Q$) of the first-order field,
with the tail neglected. The procedure is summarized in
Fig.~\ref{fig:calculation-flowchart}.
Using circular-orbit initial data and a prescribed Gaussian source
that mimics a point particle plunging from the ISCO, we compute
and decompose the first-order field and reconstruct the corresponding
metric perturbations. Nonlinear combinations of these metric
perturbations then provide the higher-order sources.

The nonlinear sources grow at large radius, requiring regularization
of their Green-function integrals.
We redefine the evolved fields using counterterms that cancel this
growth in the sources. The sources and initial and boundary data
are transformed consistently, and the field redefinition is undone
before metric reconstruction. This is an invertible change of
variables, so the large-radius regularization does not discard
contributions to the original metric perturbations.
The reconstructed metrics also supply the inputs for the next
perturbative order.

The reconstructed metric is in Regge--Wheeler gauge, where the strain
cannot be read directly from the angular metric components.
For waveform extraction at different orders, we therefore transform the metric near
future null infinity to an appropriate asymptotic gauge and read
the strain from its leading trace-free angular part.

This Supplemental Material is organized in the following way. section~\ref{sec:decomposition-of-the-green-function} extends the
Green-function decomposition to the remaining source and observer
configurations needed for the nonlinear calculation.
Section~\ref{sec:prescribed-particle-model} describes the prescribed
Gaussian mass distribution used to approximate a point particle and
explains how we compute and decompose the first-order waveform and
reconstruct the metric.
Section~\ref{sec:infinity-regularization} describes how we regularize
the nonlinear sources at large radius.
Section~\ref{sec:waveform-extraction-at-future-null-infinity} explains
how we transform the reconstructed metric to the appropriate
asymptotic gauges and extract the waveforms at future null infinity.

We use the same units, Schwarzschild coordinates, Fourier convention, multipole labels $(\ell,m)$, and wave operator $\mathcal W^{R/Z}_\ell$ as in the Letter. Let $M$ denote the black hole mass and $r$ the areal radius. The tortoise coordinate is $x=r_*=r+2M\log[r/(2M)-1]$. 

\section{Decomposition of the Green function}
\label{sec:decomposition-of-the-green-function}

The analysis in the Letter is based on the decomposition of the
Schwarzschild Green function for the Regge--Wheeler and Zerilli equations. In Ref.~\cite{Su2026}, we developed this decomposition for $x>x'>0$ and $x>0>x'$. The nonlinear calculation, however, requires the Green function for all source and observer configurations. By symmetry, the same treatment applies to $x'>x>0$ and $x'>0>x$. The two remaining cases, $0>x>x'$ and $0>x'>x$, require a different
treatment. In both cases, the Green function can still be
decomposed into a \emph{Matsubara-mode direct part}, a quasinormal-mode (QNM) sum, and a branch-cut tail. In these two cases, the direct part arises from equally spaced poles (Matsubara modes) on the imaginary $\omega$ axis rather than from branch cuts along that axis.

We introduce the notation in
Sec.~\ref{subsec:radial-equations-and-homogeneous-equations}. In
Sec.~\ref{subsec:sm-gf-decomposition}, we review the decomposition of
Ref.~\cite{Su2026} and extend it to the two remaining configurations.

\subsection{Radial Equations and Homogeneous Equations}
\label{subsec:radial-equations-and-homogeneous-equations}

The homogeneous radial equation is
\begin{equation}
[\partial_x^2+\omega^2-V_\ell]R(\omega,x)=0,
 \label{eq:radial}
\end{equation}
where $R(\omega, x)$ denotes the radial solution. $V_\ell$ is the Regge--Wheeler potential $V^{\rm RW}_\ell$ for odd parity \cite{ReggeWheelerEqn} or the Zerilli potential $V^{\rm Z}_\ell$ for even parity \cite{ZerilliEqn}. 
\begin{align}
 &V_\ell^{\rm Z}
 =\frac{2f\left[ n_\ell^2(n_\ell+1)r^3+3n_\ell^2Mr^2
 +9n_\ell M^2r+9M^3\right]}{r^3(n_\ell r+3M)^2},
 \label{eq:zerilli}
  \\
 &V_\ell^{\rm RW}
 =f(r)\left[\frac{\lambda_\ell}{r^2}-\frac{6M}{r^3}\right].
 \label{eq:rw-potential}
\end{align}
Here \(\lambda_\ell=\ell(\ell+1)\), \(n_\ell=(\ell-1)(\ell+2)/2\), and \(f(r)=1-2M/r\). We write \(\lambda=\lambda_\ell\) when the mode is clear from context.

We normalize the four homogeneous solutions to unit transmitted amplitude:
\begin{align}
\hat R_{\rm in}&\sim
\begin{cases}
e^{-i\omega x},&x\to-\infty,\\
\hat A_{\rm in}^{\rm inc}e^{-i\omega x}
+\hat A_{\rm in}^{\rm ref}e^{i\omega x},&x\to+\infty,
\end{cases}
\label{eq:scattering-conventions-1}
\\
\hat R_{\rm up}&\sim
\begin{cases}
\hat A_{\rm up}^{\rm inc}e^{i\omega x}
+\hat A_{\rm up}^{\rm ref}e^{-i\omega x},&x\to-\infty,\\
e^{i\omega x},&x\to+\infty,
\end{cases}
\label{eq:scattering-conventions-2}
\\
\hat R_{\rm down}&\sim
\begin{cases}
\hat A_{\rm down}^{\rm inc}e^{-i\omega x}
+\hat A_{\rm down}^{\rm ref}e^{i\omega x},&x\to-\infty,\\
e^{-i\omega x},&x\to+\infty,
\end{cases}
\label{eq:scattering-conventions-3}
\\
\hat R_{\rm out}&\sim
\begin{cases}
e^{i\omega x},&x\to-\infty,\\
\hat A_{\rm out}^{\rm inc}e^{i\omega x}
+\hat A_{\rm out}^{\rm ref}e^{-i\omega x},&x\to+\infty.
\end{cases}
\label{eq:scattering-conventions-4}
\end{align}
Here $\hat A_b^{\rm inc}$ and $\hat A_b^{\rm ref}$ denote the incident and reflected amplitudes in this normalization, with $b\in\{\mathrm{in,up,down,out}\}$. The frequency
dependence of the radial solutions and amplitudes is implicit.
Due to symmetry, we have 
$\Rdown(\omega)=\Rup(-\omega)$ and $\Rout(\omega)=\Rin(-\omega)$. For any two radial functions $R_1(x),R_2(x)$, define their $x$-Wronskian by $W_x[R_1,R_2]=R_1\partial_x R_2 -R_2\partial_x R_1$, and denote that of $\Rin,\Rup$ by $W_\omega =W_x[\Rin,\Rup]=2i\omega\ain$.
The boundary conditions in Eqs.~\eqref{eq:scattering-conventions-1}--\eqref{eq:scattering-conventions-4} give the scattering relations
\begin{align}
	 \Rin &=\ain\Rdown+\ainR\Rup,
  \label{eq:scattering-identities-Rin}
	 \\
  \Rup &=\ain\Rout+\aupR\Rin.
	 \label{eq:scattering-identities-Rup}
\end{align}
which are important for the decomposition of Green functions. The Chandrasekhar transformation maps homogeneous Regge--Wheeler
solutions to homogeneous Zerilli solutions. Its asymptotic form
relates the corresponding wave amplitudes~\cite{Glampedakis_2017}.

\subsection{Green Function and  Decomposition}
\label{subsec:sm-gf-decomposition}
Let $(t,x)$ and $(t',y)$ denote the observer and source points,
respectively, with $\Delta t=t-t'$ and $x,y$  their tortoise radii. We suppress the multipole index $\ell$ on the Green functions to avoid clutter. For the wave operator 
$\W_\ell=\partial_t^2-\partial_x^2+V_\ell$, define the
frequency-domain retarded Green function by
\begin{equation}
 \left[\partial_x^2+\omega^2-V_\ell(x)\right]
 \tilde G_{\rm ret}(\omega;x,y)=-\delta(x-y),
 \label{eq:frequency-green}
\end{equation}
with ingoing boundary conditions at the horizon and outgoing
boundary conditions at infinity. 
 The time-domain Green function is
\begin{equation}
 G_{\rm ret}(\Delta t;x,y)
 =\frac{1}{2\pi}
 \int_{\mathbb R+ic_{\rm B}}
 \tilde G_{\rm ret}(\omega;x,y)e^{-i\omega\Delta t}\,d\omega,
 \label{eq:inverse}
\end{equation}
where $c_{\rm B}>0$ specifies the height of the inversion contour
in the upper half-plane. These conventions give
\begin{equation}
 \W_\ell G_{\rm ret}(\Delta t;x,y)
 =\delta(\Delta t)\delta(x-y),
 \label{eq:greens-function-normalization}
\end{equation}
with $G_{\rm ret}=0$ for $\Delta t<0$.
In the free case $V_\ell=0$, this normalization yields
$ G_{\rm ret}(\Delta t;x,y)  =\frac12\Theta\!\left(\Delta t-|x-y|\right)$, where $\delta$ and $\Theta$ denote the Dirac delta function and Heaviside step function, respectively.

The frequency-domain Green function is constructed from the
homogeneous radial solutions $\Rin$ and $\Rup$:
\begin{equation}
    \tilde{G}_{\rm ret}(\omega;x,y)
    = -\frac{\Rin(x_<)\Rup(x_>)}{2i\omega\ain},
    \label{eq:freqeucy-domain-gf-construction}
\end{equation}
where $x_< = \min(x,y)$ and $x_> = \max(x,y)$.
We define the two time scales $d=|x-y|$ and $s=|x|+|y|$.
Here $d$ is the direct radial null travel time, whereas $s$ is a time threshold in the contour decomposition.
The form of this decomposition depends on the positions of the source and observer relative to the tortoise-coordinate origin.

When $xy<0$ (crossed configuration), the source and observer lie on opposite sides of the
origin, so $d=s$. In this case, we can deform the inverse Fourier
contour for the full Green function in
Eq.~\eqref{eq:inverse} without first splitting the frequency-domain Green function into separate terms. The frequency-domain Green function has a
branch cut along the negative imaginary axis (NIA) and
quasinormal-mode (QNM) poles in the lower half-plane. Off-axis QNM
poles occur in pairs related by $\omega\mapsto-\omega^*$.
%%%
%%%
%%%
\begin{figure}[h!]
 \centering
 \includegraphics[width=\columnwidth]{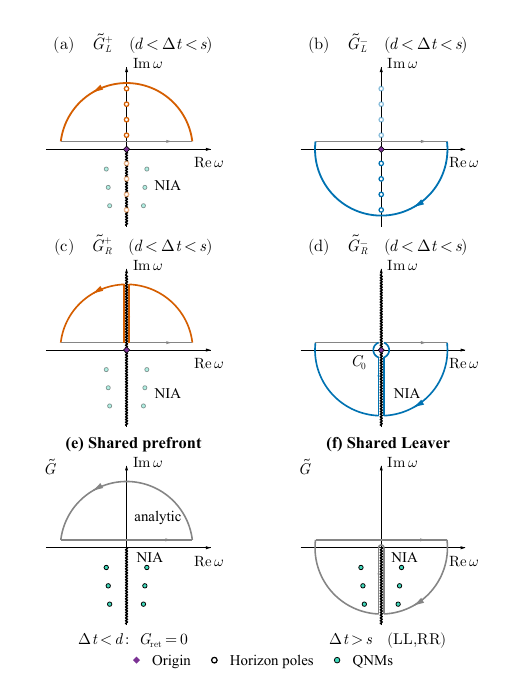}
 \caption{
 Inverse-Fourier contours for the retarded Green function.
 (a,b) LL and (c,d) RR closures for $d<\Delta t<s$;
 (e) full-kernel upper closure for $\Delta t<d$;
 (f) full-kernel Leaver closure for $\Delta t>s$.
 Orange and blue contours correspond to the $+$ and $-$ pieces;
 gray contours in (e,f) refer to the full kernel.
 Zigzags denote branch cuts~\cite{Leaver1986Spectral}. Purple diamonds, open circles,
 and filled cyan circles mark the origin, Matsubara
 poles and ordinary QNM poles, respectively.
 }
 \label{fig:sm-perturbative-framework}
\end{figure}

For the right/right (RR) configuration, $x,y>0$, we use
Eq.~\eqref{eq:scattering-identities-Rin} to express $\Rin$ in the basis
$\{\Rup,\Rdown\}$. The frequency-domain Green function then splits
as $\tilde G_{\rm ret}=\tilde G_R^-+\tilde G_R^+$, with
\begin{align}
 \tilde G_R^-&=-\frac{\Rup(x_>)\Rdown(x_<)}{2i\omega},
 \label{eq:splits1}\\
 \tilde G_R^+&=-\frac{\ainR}{\ain}
 \frac{\Rup(x)\Rup(y)}{2i\omega}.
 \label{eq:splits2}
\end{align}
Both terms have branch cuts extending from $\omega=0$ along the
positive imaginary axis (PIA) and the NIA.
The term $\tilde G_R^+$ also contains the QNM poles in the lower
half-plane. The discontinuities across the PIA cut cancel in the sum, as required by the analyticity of the full retarded Green function in the upper half-plane. The origin of these poles and branch cuts has been analyzed in Ref.~\cite{Su2026}.

For the left/left (LL) configuration, $x,y<0$, we instead use
Eq.~\eqref{eq:scattering-identities-Rup} to express $\Rup$ in the basis
$\{\Rin,\Rout\}$. The split $\tilde G_{\rm ret}=\tilde G_L^-+\tilde G_L^+$ is
\begin{align}
 \tilde G_L^-&=-\frac{\Rin(x_<)\Rout(x_>)}{2i\omega},
 \label{eq:splits3}\\
 \tilde G_L^+&=-\frac{\aupR}{\ain}
 \frac{\Rin(x)\Rin(y)}{2i\omega}.
 \label{eq:splits4}
\end{align}
The term $\tilde G_L^-$ has no branch cut. Its Matsubara-mode poles  \cite{Motohashi_2026}
lie on the imaginary axis, with spacing
$\Delta\operatorname{Im}\omega=1/(4M)$ along each sequence.
The PIA sequence comes from $\Rout$, and the NIA sequence from
$\Rin$. The term $\tilde G_L^+$ contains the QNM poles and a branch
cut along the NIA, but no PIA cut. Its PIA Matsubara-mode poles come
from $\aupR$. At generic NIA Matsubara frequencies, a pole of $\ain$
in the denominator cancels one of the two $\Rin$ singularities,
leaving a simple pole in $\tilde G_L^+$.

The two configurations use the same contour closures away from the
thresholds. For $\Delta t<d$, we close both terms in the upper half-plane,
which is equivalent to closing the contour for the full Green
function [Fig.~\ref{fig:sm-perturbative-framework}(e)]. The retarded response vanishes in this interval. For $d<\Delta t<s$, we close the $+$ term in the upper half-plane and the $-$ term in the lower half-plane [Fig.~\ref{fig:sm-perturbative-framework}(a,b) for LL and (c,d) for RR].
Their combined contribution defines the \emph{Matsubara-mode direct part}
in the LL configuration and the \emph{branch-cut direct part} in the
RR configuration~\cite{Su2026}. For $\Delta t>s$, we close the contour for the full Green function in the lower
half-plane, recovering the Leaver contour
[Fig.~\ref{fig:sm-perturbative-framework}(f)]. The response in this
interval includes the QNM pole contributions and the NIA cut
contribution, which gives, in particular, the time-domain tail \cite{PhysRevD.88.044022,PhysRevD.92.124055,casals2026highordergravitationallatetimetails}.

\begin{figure*}[t]
 \centering\includegraphics[width=.9\textwidth]{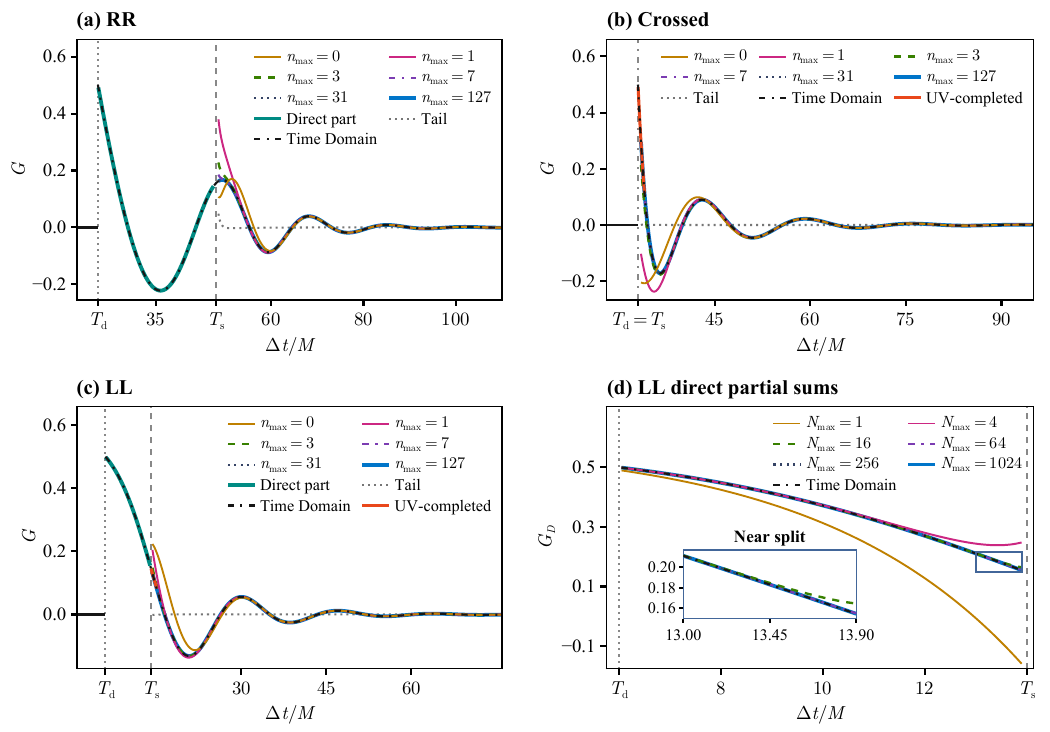}
\caption{
Decomposition of the $\ell=2$ Zerilli Green function for the RR, crossed, and LL configurations in panels (a), (b), and (c), respectively.
The black dash-dotted curves give the Green function computed using the time-domain method.
The green curves in (a) and (c) show the \emph{branch-cut direct part} and the \emph{Matsubara-mode direct part}, respectively.
In (a), the imaginary-axis integrals are truncated at $M|\operatorname{Im}\omega|=16$.
In (c), the Matsubara sum includes horizon-pole indices $1\leq N\leq1024$, together with the origin contribution.
Panel (d) shows the corresponding LL direct partial sums through $N_{\max}$; the inset magnifies their behavior near $T_s$.
The curves labeled by $n_{\max}$ contain ordinary QNM pole sums through that index, added to the common contribution labeled ``Tail,'' which includes the continuous negative-imaginary-axis cut and the separate on-axis algebraically special term.
The curves labeled ``UV-completed'' in (b) and (c) supplement the numerically computed QNMs through $n=128$ with extrapolated contributions from $129\leq n\leq4096$, and extend the cut integral using a high-frequency WKB approximation~\cite{LargeFreqBranchCut,PhysRevD.87.064010}.
The WKB expression is matched at $M|\operatorname{Im}\omega|=12$ and integrated up to $M|\operatorname{Im}\omega|=1024$.
These additions improve agreement just after $T_s$.
The observer and source radii are $(r,r')/M=(30,10)$, $(20,2.01)$, and $(2.09496,2.00495)$ in (a), (b), and (c), respectively.
On the horizontal axis $\Delta t/M$, the gray dotted and dashed lines mark $T_d=|x-y|/M$ and $T_s=(|x|+|y|)/M$, respectively.
Where the two thresholds coincide, a single dash-dotted line marks their common value.
}
 \label{fig:greenmodes}
\end{figure*}

Figure~\ref{fig:greenmodes} compares contour reconstructions of the \(\ell=2\) Zerilli Green function with direct time-domain results obtained using the characteristic method~\cite{Jonsson_2020,O_Toole_2021} for the RR, crossed, and LL configurations.
The direct contributions reproduce the early response in the RR and LL cases, whereas the crossed configuration has no direct part interval.
The QNM sums are particularly sensitive to the overtone cutoff $n_{\max}$ near their onset.
The high-frequency completion combines an asymptotic approximation to the branch-cut contribution~\cite{PhysRevD.87.064010,LargeFreqBranchCut} with an extrapolation of the high-overtone QNM contribution, improving agreement in panels (b) and (c).
Panel (d) separately illustrates the convergence of the LL direct contribution as the Matsubara-mode cutoff $N_{\max}$ is increased, including near the threshold separating the direct and subsequent responses.

The purpose of this subsection is to clarify the spectral origin of the direct, QNM, and tail contributions. For computational efficiency, we evaluate the retarded Green function using the equivalent time-domain formulation through the characteristic method~\cite{Jonsson_2020,O_Toole_2021}. We isolate the direct contribution by restricting the source-time integration to the interval prescribed by the contour decomposition. In the calculations below, \(D\) denotes this direct contribution and \(Q\) denotes the response generated by the QNM-pole sum, consistent with the notation in the main text. We neglect the tail contribution as an approximation.

\section{Prescribed Particle Model}
\label{sec:prescribed-particle-model}

We compute the even-parity $(\ell,m)$ modes of Schwarzschild
perturbations sourced by a prescribed Gaussian cloud of mass $\eta M$
and proper width $\sigma$. As discussed in the Letter, we adopt this
finite-width source to simplify the subsequent nonlinear calculation.

The cloud center $(r_p,\pi/2,\phi_p)$ plunges along an equatorial geodesic with specific energy $E$ and specific angular momentum $L_p$ \cite{SchISCOPlungeOrbit}. The trajectory is determined by
\begin{align}
 v_r &\equiv \frac{u_p^r}{E}
 =-\frac{1}{E}\sqrt{
 E^2-f(r_p)\left(1+\frac{L_p^2}{r_p^2}\right)},\\
 v_\phi &\equiv \frac{r_p}{\sqrt{f(r_p)}}\dot{\phi}_p
 =\frac{\sqrt{f(r_p)}\,L_p}{Er_p}.
\end{align}
Here $v_r$ and $v_\phi$ are the radial and azimuthal
three-velocity components measured by a local static observer at the cloud center. 
The quantities $u_p^r$ and $u_p^\phi$ are components of the center's four-velocity, defined by $u_p^r=dr_p/d\tau_p$ and $u_p^\phi=d\phi_p/d\tau_p$, where $\tau_p$ is proper time. We use $f_p=f(r_p)$ and $\dot\phi_p=d\phi_p/dt$. The Lorentz factor is $\gamma=E/\sqrt{f_p}$.
We can also define $U^{\hat\mu}=\gamma(1,v_r,0,v_\phi)$,
the cloud four-velocity in the static orthonormal tetrad. The stress tensor of the cloud is
$T^{(1)\mu\nu}=\rho U^\mu U^\nu$, where $\rho$ is the rest-mass density. At each point on a constant-$t$ slice, we assign the center's velocity to the local static orthonormal tetrad.

Completing the square in the boosted Gaussian gives
\begin{equation}
 \rho=\mathcal A(t)\exp\!\left[
 -\frac{(x-x_p)^2}{2w_x^2}
 -\frac{(\theta-\frac{\pi}{2})^2}{2w_\theta^2}
 -\frac{(\phi-\Phi_p)^2}{2w_\phi^2}
 \right],
\end{equation}
where $x_p$ is the tortoise coordinate of the cloud center, $x_p=x(r_p)$.
Here $w_x=\sigma\sqrt{a_p}/E$,
$w_\theta=\sigma/r_p$, $w_\phi=w_\theta/\sqrt{a_p}$, and
$\Phi_p=\phi_p-u_p^rL_p(x-x_p)/(r_p^2a_p)$
with $a_p=1+L_p^2/r_p^2$.
The widths $w_x$, $w_\theta$, and $w_\phi$ describe the radial extent in $x$, the polar angular extent, and the azimuthal angular extent at fixed $x$, respectively. The corresponding local width in areal radius is $w_r\simeq f_pw_x$. The dimensionless factor
$a_p=1+\gamma^2v_\phi^2$ encodes azimuthal Lorentz contraction, while $\Phi_p$ is the azimuthal center at each $x$, including the radial--azimuthal correlation induced by the boost. The azimuthal difference is taken in the principal interval $(-\pi,\pi]$. We fix $\mathcal A(t)$ by
\begin{equation}
 \int_{\Sigma_t}\rho\gamma\,d\Sigma=\eta M,
 \qquad
 d\Sigma=r^2\sqrt f\,dx\,d\Omega.
\end{equation}

% Requires amsmath and amssymb.
% The bibliography key MartelPoisson follows the existing manuscript.

\subsection{First-order waveform}
\label{sec:first-order-waveform}

We use unit-normalized scalar harmonics to define the even-parity vector and trace-free tensor harmonics by $Y_A=D_A Y_{\ell m}$, $Y_{AB}=\left(D_A D_B+\frac{\lambda} {2}\Omega_{AB}\right)Y_{\ell m}$, with $\Omega^{AB}Y_{AB}^{\ell m}=0$.
Here $\Omega_{AB}$ is the unit-sphere metric and $D_A$ is its covariant derivative. Angular indices on the harmonics are raised with $\Omega^{AB}$. For $F_{\mu\nu}^{(1)} \equiv 8\pi T_{\mu\nu}^{(1)}$ and $a,b\in\{t,x\},\, A,B\in\{\theta,\phi\}$, the harmonic coefficients are
\begin{align}
  F_{ab}^{(1),\ell m}
  &=\int F^{(1)}_{ab}\overline{Y_{\ell m}}\,d\Omega,
  \\
  F_a^{(1),\ell m}
  &=\frac{1}{\lambda}\int F^{(1)}_{aB}\overline{Y}^{\,B}\,d\Omega,
  \\
  F_\circ^{(1),\ell m}
  &=\frac12\int \Omega^{AB}F^{(1)}_{AB}\overline{Y_{\ell m}}\,d\Omega,
  \\
  F_T^{(1),\ell m}
  &=\frac{2}{\lambda(\lambda-2)}
       \int F^{(1)}_{AB}\overline{Y}^{\,AB}\,d\Omega .
\end{align}

We consider only the even-parity sector.
The Zerilli--Moncrief master variable \cite{MONCRIEF1974323} $\Psi_{\ell m}^{(1)}$ satisfies
the following equation~\cite{MartelPoisson}:
\begin{align}
   \W_\ell\Psi_{\ell m}^{(1)} 
   &= S_{\ell m}^{(1)} \equiv 
  -f\left(\frac{4\mathcal Q_r^{(1)}}{\Lambda}
           -\frac{\mathcal Q_\sharp^{(1)}}{r}\right)
  +\frac{4fr^2}{\lambda\Lambda}\,\partial_x\mathcal Q^{(1)}
  \nonumber\\
  &-\frac{2f}{\lambda\Lambda}
  \left(\frac{24M\mathcal Q_{rr}^{(1)}}{\Lambda}
        +2rf\mathcal Q_\flat^{(1)}
        +\frac{rC}{\Lambda}\mathcal Q^{(1)}\right),
  \label{eq:first-order-mp-source}
\end{align}
with $\Lambda=\mu+6M/r$, $C=\mu(\mu-2)+12(\mu-3)\frac Mr+84\frac{M^2}{r^2}$ and $\mu=\lambda_\ell-2$.
Here $\mathcal Q^{(1)}=(F_{xx}^{(1)}-F_{tt}^{(1)})/f$,
  $\mathcal Q_r^{(1)}=2F_x^{(1)}$,
  $\mathcal Q_{rr}^{(1)}=F_{xx}^{(1)}$,
  $\mathcal Q_\flat^{(1)}=2r^{-2}F_\circ^{(1)}$,
  $\mathcal Q_\sharp^{(1)}=2F_T^{(1)}$.
  
Here we suppress the mode labels on the harmonic coefficients of $F^{(1)}$.
The harmonic projections and the Zerilli source formula above remain the same form at higher perturbative orders, with $(1)$ replaced by $(n)$.
The effective tensor source $F^{(n)}$ then includes both the order-$n$ matter contribution and the nonlinear terms constructed from lower-order metric perturbations.
Here $\Psi_{\ell m}^{(n)}$ denotes the variable obtained by applying the same linear Moncrief operator to $h_{\mu\nu}^{(n)}$, before any field redefinition.

We evolve the master variable on hyperboloidal slices \cite{PhysRevD.83.127502, Panosso_Macedo_2024} with compactified
radius $s$, time coordinate $\tau$, and height function $h(s)$ defined by
\begin{align}
    s    &=2M/r{\color{blue},} \\
    \tau &=t-h(s){\color{blue},} \\
    h(s) &=2M\,[s^{-1}-\log s-\log(1-s)].
\end{align}
The future horizon and future null infinity lie at the outflow endpoints $s=1$ and $s=0$, respectively.

We calculate the waveform from an ISCO plunge using the Gaussian cloud described above. Initializing the field at zero while the source is already present would produce a spurious initial burst \cite{JunkRadiation}, which could contaminate the nonlinear sources and the resulting higher-order waveforms. We therefore approximate the pre-plunge field by the steady response to a circular cloud, substantially reducing this initial transient.

For constructing initial data, write the Zerilli-Moncrief source
\begin{equation}
 S_{\ell m}^{(1),\rm circ}(t,x)
 =s_{\ell m}^{(1),\rm circ}(x)e^{-i\omega_m(t-t_{\rm ref})},
 \qquad \omega_m=m\Omega_c,
\end{equation}
where $\Omega_c$ is the circular orbital frequency at the ISCO. We obtain $s_{\ell m}^{(1),\rm circ}(x)$ by projecting the circular-cloud stress tensor onto the even-parity harmonics and applying the Zerilli source map at some value of time $t=t_{\rm ref}$.
The forced radial amplitude satisfies
\begin{equation}
 \left(\partial_x^2+\omega_m^2-V_\ell\right)
 \psi_{\ell m}^{(1),\rm circ}=-s_{\ell m}^{(1),\rm circ}.
\end{equation}
For $m\ne0$ we impose ingoing behavior at the horizon and outgoing behavior at infinity.
For $m=0$ we use the static solution that is regular at the horizon and decays at infinity.
We solve for the hyperboloidal amplitude
$\Phi_{\ell m}^{(1),\rm circ}(s) =e^{-i\omega_mh(s)}\psi_{\ell m}^{(1),\rm circ}(x(s))$
on the evolution grid. Regularity of the transformed field at the compactified endpoints implements the retarded boundary conditions.

We join the initial circular orbit to the plunge at the stress level through
$T^{(1)\mu\nu}=(1-w)T_{\rm circ}^{\mu\nu}
+wT_{\rm plunge}^{\mu\nu}$. The weight is
$w=\zeta(z)/[\zeta(z)+\zeta(1-z)]$ with $z=(t+880M)/(80M)$, where
$\zeta(z)=e^{-1/z}$ for $z>0$ and zero otherwise.

We choose the initial slice $\Sigma_0$, defined by $\tau=\tau_0$, before the transition within the numerical source support. The total initial data are
\begin{align}
 \left.\Psi_{\ell m,\rm tot}^{(1)}\right|_{\Sigma_0}
 &=e^{-i\omega_m(\tau_0-t_{\rm ref})}
   \Phi_{\ell m}^{(1),\rm circ}(s),
   \label{eq:init-total}
   \\
 \left.\partial_\tau\Psi_{\ell m,\rm tot}^{(1)}\right|_{\Sigma_0}
 &=-i\omega_m
   \left.\Psi^{(1)}_{\ell m,\rm tot}\right|_{\Sigma_0}.
 \label{eq:init-total-time-derivative}
\end{align}
We evolve these data with the Zerilli equation
driven by the source projected from the joined stress tensor. The direct part of the initial field is determined from the same circular past. Its radial amplitude is
\begin{align}
 \psi_{\ell m,D}^{(1),\rm circ}(x)
 &=\int_{xy>0}dy\,s^{(1),\rm circ}_{\ell m}(y) 
 \nonumber \\
 &\times 
  \int_{|x-y|}^{|x|+|y|}d\Delta t\,
  G_{\rm ret}(\Delta t;x,y)e^{i\omega_m\Delta t},
  \label{eq:Psi_D}
\end{align}
where $y$ is the source tortoise coordinate and
$G$ is the retarded Zerilli Green function. Consequently,
\begin{align}
 \left.\Psi^{(1)}_{\ell m,D}\right|_{\Sigma_0}
 &=e^{-i\omega_m[{\tau_0+h(s(x))-t_{\rm ref}}]}
   \psi_{\ell m,D}^{(1),\rm circ}(x),
   \label{eq:init-direct-part}
   \\
\left.\partial_\tau\Psi^{(1)}_{\ell m,D}\right|_{\Sigma_0}
 &=-i\omega_m
   \left.\Psi^{(1)}_{\ell m,D}\right|_{\Sigma_0}.
  \label{eq:init-direct-part-time-derivative}
\end{align}
The initial data for the Q part follow by subtracting the direct part initial data from the total initial data. The data in
Eqs.~\eqref{eq:init-total},
\eqref{eq:init-total-time-derivative},
\eqref{eq:init-direct-part}, and
\eqref{eq:init-direct-part-time-derivative}
give the field and its time derivative on the initial hyperboloidal slice, including the response to the prescribed circular source history prior to that slice.

For an observation event $(t,x)$, define
$t_i(y)=\tau_0+h(2M/r(y))$, $t_c=t-|x|-|y|$, and $t_d=t-|x-y|$, where $r(y)$ is the areal radius corresponding to the source tortoise coordinate $y$.
All convolutions below use the full retarded Green function
$G_{\rm ret}=G_{\rm ret}(t-t';x,y)$.
We implement the direct contribution identified in
Sec.~\ref{sec:decomposition-of-the-green-function} by restricting
the source integration to $xy>0$ and $t_c<t'<t_d$.
The fields satisfy~\cite{ma2026promptresponseplungingsources}
\begin{align}
\Psi_{\ell m,\rm tot}^{(1)}(t,x)
&=\int_{-\infty}^{\infty}dy
  \int_{t_i(y)}^\infty dt'\,
  G_{\rm ret}S^{(1)}_{\ell m}(t',y)
  \nonumber\\
&\quad+\Psi_{\ell m,\Sigma_0}^{(1)}(t,x),
\label{eq:plunge-rw-total}
\\
\Psi_{\ell m,D}^{(1)}(t,x)
&=\int_{xy>0}dy
  \int_{\max\{t_c,t_i(y)\}}^{t_d}dt'\,
  G_{\rm ret}S^{(1)}_{\ell m}(t',y)
  \nonumber\\
&\quad+\Psi_{\ell m,D,\Sigma_0}^{(1)}(t,x),
\label{eq:plunge-rw-direct}
\\
\Psi_{\ell m,Q}^{(1)}(t,x)
&=\Psi_{\ell m,\rm tot}^{(1)}(t,x)-\Psi_{\ell m,D}^{(1)}(t,x).
\label{eq:plunge-rw-qnm}
\end{align}
Whenever the upper time limit is smaller than the lower limit,
the corresponding integral is defined to vanish.

The contributions from the circular source history before
$\Sigma_0$ are
\begin{align}
\Psi_{\ell m,\Sigma_0}^{(1)}(t,x)
&=\int_{-\infty}^{\infty}dy
  \int_{-\infty}^{t_i(y)}dt'\,
  G_{\rm ret}S_{\ell m}^{(1),\rm circ}(t',y),
\label{eq:Psi-0}
\\
\Psi_{\ell m,D,\Sigma_0}^{(1)}(t,x)
&=\int_{xy>0}dy
  \int_{t_c}^{\min\{t_d,t_i(y)\}}dt'\,
  G_{\rm ret}S_{\ell m}^{(1),\rm circ}(t',y).
\label{eq:Psi-D-0}
\end{align}
These history terms are evaluated at the observation event $(t,x)$.
In particular, $\Psi_{\ell m,\Sigma_0}(t,x)$ is the propagated
contribution of the total initial data, including both the initial
field and its time derivative.
On $\Sigma_0$, its value agrees with
$\left.\Psi_{\ell m,\rm tot}\right|_{\Sigma_0}$
in Eq.~\eqref{eq:init-total}, and its time derivative agrees with
the prescribed initial time derivative.
Empty intervals contribute zero. The periodic past
uses the retarded prescription. In the total evolution, the first history term (Eq.~\eqref{eq:Psi-0}) is carried by the circular initial data. The full direct source-history integral includes the second term (Eq.~\eqref{eq:Psi-D-0}). Derivatives of the direct integral retain the contributions from its moving endpoints.

At first order in gravitational perturbation theory, the total and $D/Q$ strain modes at future null infinity are
\begin{equation}
 H_{\ell m,A}^{(1)}(u)
 =\frac12\sqrt{\frac{(\ell+2)!}{(\ell-2)!}}\,
  \lim_{x\to+\infty}\Psi^{(1)}_{\ell m,A}(u+x,x),
\end{equation}
where $u=t-x$ and $A\in\{\mathrm{tot},D,Q\}$. Each
$H_{\ell m,A}^{(1)}$ multiplies ${}_{-2}Y_{\ell m}/r$ in the corresponding expansion of $h_+-ih_\times$. At higher orders in gravitational perturbation theory, the relation between the master variables and the strain includes nonlinear corrections, which we discuss below.

\subsection{Metric Reconstruction}
\label{subsec:sm-metric-reconstruction}

The effective source at second order depends on the first-order
metric and its derivatives throughout the computational domain.
We therefore reconstruct the local first-order metric from the
evolved master variable and the prescribed stress tensor.

Before fixing the gauge, the even-parity perturbation has the
harmonic decomposition
\begin{align}
  h_{ab}^{(1),\mathrm{even}}
  &=\sum_{\ell m}h_{ab}^{(1),\ell m}Y_{\ell m},
  \label{eq:decomposition-hab}
  \\
  h_{aB}^{(1),\mathrm{even}}
  &=\sum_{\ell m}j_a^{(1),\ell m}Y_B^{\ell m},
  \label{eq:decomposition-haB}
  \\
  h_{AB}^{(1),\mathrm{even}}
  &=r^2\sum_{\ell m}
    \left(
      K^{(1),\ell m}\Omega_{AB}Y_{\ell m}
      +G^{(1),\ell m}Y_{AB}^{\ell m}
    \right).\label{eq:hAB}
\end{align}
All mode amplitudes depend only on $(t,x)$.
The functions $h_{ab}^{(1),\ell m}$ describe the time--radial
components, while $j_a^{(1),\ell m}$ describe the mixed
time--angular and radial--angular components.
The functions $K^{(1),\ell m}$ and $G^{(1),\ell m}$ describe the angular trace and trace-free parts, respectively.

For a symmetric tensor $X_{\mu\nu}$, we denote its projection onto a fixed even-parity $(\ell,m)$ mode by $\mathfrak P_{\ell m}[X]$.
This projection acts on the angular dependence at fixed $(t,x)$ and returns the corresponding single-mode tensor:
\begin{align}
  \bigl(\mathfrak P_{\ell m}[X]\bigr)_{ab}
  &=
  k_{ab}^{\ell m}[X]Y_{\ell m},
  \label{eq:ab-projection}
  \\
  \bigl(\mathfrak P_{\ell m}[X]\bigr)_{aB}
  &=
  j_{a,\ell m}[X]Y_B^{\ell m},
  \label{eq:aB-projection}
  \\
  \bigl(\mathfrak P_{\ell m}[X]\bigr)_{AB}
  &=r^2\left(
      K_{\ell m}[X]\Omega_{AB}Y_{\ell m}
      +G_{\ell m}[X]Y_{AB}^{\ell m}
    \right).
  \label{eq:AB-projection}
\end{align} 
Here $k_{ab}^{\ell m}[X]$, $j_{a,\ell m}[X]$, $K_{\ell m}[X]$, and $G_{\ell m}[X]$ are the harmonic amplitudes of $X_{\mu\nu}$.
For example, the trace-free angular amplitude is
\begin{equation}
  G_{\ell m}[X]
  =\frac{2}{r^2\lambda\mu}
    \int X_{AB}\overline{Y}_{\ell m}^{\,AB}\,d\Omega,
    \label{eq:GAB-projection}
\end{equation}
where angular indices are raised with $\Omega^{AB}$.
For a fixed mode, we suppress $(\ell,m)$ and write these amplitudes as $j_a[X]$, $K[X]$, and $G[X]$.
In particular, $G[\mathfrak P_{\ell m}[X]]=G_{\ell m}[X]$.

For each mode with $\ell\geq2$, we impose Regge--Wheeler gauge,
\begin{equation}\label{eq:RW gauge}
  j_t^{(1),\ell m}=j_x^{(1),\ell m}
  =G^{(1),\ell m}=0.
\end{equation}
The three conditions in Eq.~(S50) completely fix the even-parity gauge for $\ell\geq2$.
The remaining metric amplitudes are $h_{tt}^{(1),\ell m}$, $h_{tx}^{(1),\ell m}$, $h_{xx}^{(1),\ell m}$, and $K^{(1),\ell m}$.
The radiative information is encoded in these amplitudes and can be represented by the Zerilli--Moncrief master variable.
Suppressing the mode labels, we define $h_{\circ}^{(1)}=r^2K^{(1)}$.
In this gauge, the Martel--Poisson normalization~\cite{MartelPoisson} of the master variable is
\begin{equation}
  \Psi^{(1)}=\Psi_{\ell m}^{(1)}
  =\frac{2r}{\lambda}
   \left[
     K^{(1)} +\frac{2}{\Lambda} \left(h_{xx}^{(1)}-r\,\partial_x K^{(1)}\right)
   \right].
   \label{eq:zerilli-moncrief-map}
\end{equation}
The linear differential expression on the right-hand side defines the Moncrief map in Regge--Wheeler gauge. We use the same map at higher perturbative orders.

The sourced reconstruction used in our model is
\begin{align}
  h_\circ^{(1)}
  &=r^2\Psi_{,x}^{(1)}+p_Z\Psi^{(1)}-k_ZF^{(1)}_{tt}, \label{eq:first-order-rw-inverse-o}\\
  h_{xx}^{(1)}
  &=\frac{\Lambda\lambda r\Psi^{(1)}
      +4r\,\partial_xh_\circ^{(1)}
      -2(\Lambda+4f)h_\circ^{(1)}}{4r^2},\\
  h_{tt}^{(1)}
  &=h_{xx}^{(1)}+2fF_T^{(1)},\\
  h_{tx}^{(1)}
&=r\Psi_{,tx}^{(1)}+rb_Z\Psi_{,t}^{(1)}
    +\frac{2r^2}{\lambda}F_{tx}^{(1)}
    -\frac{4r^3}{\lambda\Lambda}\,\partial_tF_{tt}^{(1)},
  \label{eq:first-order-rw-inverse}
\end{align}
where
$p_Z=(\lambda\mu r^2+6M\mu r+24M^2)/[2(\mu r+6M)]$,
$k_Z=4r^5/[\lambda(\mu r+6M)]$ and
$b_Z=[\mu(1-3M/r)-6M^2/r^2]/(r\Lambda)$.

The harmonic decomposition and the Regge--Wheeler-gauge reconstruction formulas above (Eq.~\eqref{eq:decomposition-hab}-Eq.~\eqref{eq:first-order-rw-inverse}) apply at every perturbative order, with $(1)$ replaced by $(n)$.
Here $F^{(n)}$ is the effective tensor source defined above, and $\Psi^{(n)}$ is the original master variable constructed from $h^{(n)}$ using the linear Moncrief operator.
We denote this sourced reconstruction by
$h^{(n)}=\mathcal R_\ell[\Psi^{(n)},F^{(n)}]$,
suppressing output $(\ell,m)$ labels when unambiguous.
The first-order metric is decomposed as
\begin{align}
  h_{\rm tot}^{(1)}
  &=\mathcal R_\ell[\Psi_{\rm tot}^{(1)},F^{(1)}],
  \nonumber\\
  h_Q^{(1)}
  &=\mathcal R_\ell[\Psi_Q^{(1)},0],
  \qquad
  h_D^{(1)}=h_{\rm tot}^{(1)}-h_Q^{(1)}.
\end{align}
At higher orders, the effective sources can contain terms that grow or decay too slowly at large radius, causing the retarded Green-function integrals to diverge. We address this issue through the regularization procedure described in the next section.

\section{Regularization at Infinity}
\label{sec:infinity-regularization}

This section explains how we obtain finite
nonlinear waveforms at future null infinity by redefining
the master variables used in the evolution.

Nonlinear Regge--Wheeler--Zerilli equations contain effective
sources constructed from lower-order perturbations.
In Regge--Wheeler gauge, these perturbations can contain terms that grow with radius because of the coordinate choice. Their nonlinear products enter the effective sources, so growth in these sources does not
by itself imply that the physical radiation grows at infinity.
These sources can grow or decay too slowly at large radius,
so their unregularized Green-function integrals might not
have a finite limit at future null infinity.
This difficulty arises even for the total source, before
any decomposition into coupling channels for $D$ and $Q$.
In studies of second-order Schwarzschild quasinormal modes,
Nakano and Ioka addressed it by redefining the master
variable with a quadratic expression in the first-order
field~\cite{NakanoIoka}.
More general second-order constructions use the same freedom
to improve the asymptotic behavior of the master variable
and its source~\cite{BrizuelaMartinGarciaTiglio2009}.

Our second-order calculation follows this approach.
However, a subtraction that regularizes the total source does not automatically regularize each D/Q coupling channel.
Individual channels can contain growing terms that cancel only when the channel sources are added.
We therefore construct an additional \emph{counterterm} from the actual large-radius expansion of each $D/Q$ coupling channel.
Here, a counterterm is an expression used to redefine the master variable so that its source decays sufficiently fast at large radius. This change of variables is undone when reconstructing
the metric and extracting the waveform; it does not discard part of the original response.
The procedure below applies to both the second-order sources
and the third-order sources, with the counterterm chosen
according to their respective asymptotic behavior.

Section~\ref{subsec:outer-field-redefinition} defines the field redefinition and shows how the counterterms cancel the growing or slowly decaying source terms.
Section~\ref{subsec:asymptotic-source-expansion}
explains how we expand the lower-order master fields
and obtain the large-radius source coefficients needed
to construct these counterterms.
Section~\ref{subsec:switch-off-regularization} explains why and how we gradually switch off the separate regularization of channels containing $D$ as their sources in the outer region effectively disappear after the cloud crosses $x_p=0$.

\subsection{Regularization based on outer field redefinition}
\label{subsec:outer-field-redefinition}

For a fixed output mode $(\ell,m)$, the index $c$ labels a nonlinear source channel, specified by the $D/Q$ components of the lower-order metric fields entering the coupling.
For the quadratic geometric source,
$c\in\{DD,DQ,QQ\}$, where $DQ$ includes both quadratic cross terms.
For the pure cubic source, $c\in\{DDD,DDQ,DQQ,QQQ\}$,
where $DDQ$ denotes the sum of the contributions with inputs
$(D,D,Q)$, $(D,Q,D)$, and $(Q,D,D)$.
These contributions are equal because $G^{(3)}$ is symmetric,
so the $DDQ$ source is three times the contribution from $(D,D,Q)$.
The $DQQ$ channel is defined in the same way, with $D$ and $Q$ exchanged.
For mixed third-order terms,
$c=X(YZ)$, where $X\in\{D,Q\}$ identifies the first-order field
and $YZ\in\{DD,DQ,QQ\}$ the second-order field.
For each source type, we use
$c=\mathrm{tot}$ for the independently evaluated unsplit source.

The index $c$ on $\Phi_c^{(n)}$, $\mathcal S_c^{(n)}$,
and $\delta \Phi_c^{(n)}$ labels the field, effective source,
and counterterm for the same coupling channel, while
$n$ denotes the perturbative order.
Output multipole labels $(\ell,m)$ are suppressed below.
The Regge-Wheeler or Zerilli equation takes the form
$\mathcal W_\ell\Phi_c^{(n)}=\mathcal S_c^{(n)}$.
We introduce the outer field counterterm $\delta \Phi_c^{(n)}$
through
\begin{align}
  \Phi_c^{(n),\mathrm{reg}}
  &=\Phi_c^{(n)}+\epsilon_n\chi \delta \Phi_c^{(n)},
  \\
  \mathcal S_c^{(n),\mathrm{reg}}
  &=\mathcal S_c^{(n)}
    +\epsilon_n\mathcal W_\ell(\chi \delta \Phi_c^{(n)}),
  \label{eq:reg-outer-definition}
\end{align}
with $\epsilon_2=1$ and $\epsilon_3=-1$,
following our sign conventions at each order.
The counterterms are chosen to cancel the growing
or insufficiently decaying terms in the large-radius
expansion of the source.
Here $\chi(x)$ is a smooth, time-independent radial
window that vanishes in the inner region and equals
unity sufficiently far from the black hole.
It multiplies only the field counterterm.
Metric reconstruction and waveform extraction include
the inverse field redefinition,
$ \Phi_c^{(n)} =\Phi_c^{(n),\mathrm{reg}}-\epsilon_n\chi \delta \Phi_c^{(n)}$. 
With the initial and boundary data transformed consistently and the field redefinition undone in waveform extraction, the reconstructed waveform is independent of the choice of $\chi$.

All derivatives of the window must be retained:
\begin{equation}
  \mathcal W_\ell(\chi \delta \Phi_c^{(n)})
  =\chi\mathcal W_\ell \delta \Phi_c^{(n)}
   -2\chi_x \delta \Phi_{c,x}^{(n)}-\chi_{xx} \delta \Phi_c^{(n)},
  \label{eq:reg-switch-derivatives}
\end{equation}
where $\delta \Phi_c^{(n)}$ denotes any of the field counterterms and $x$ derivatives hold Schwarzschild time $t$ fixed.
For $\delta \Phi_c^{(n)}=\delta \Phi_c^{(n)}(u,r)$, we use
$\delta \Phi_{c,x}^{(n)}=f\delta \Phi_{c,r}^{(n)}-\delta \Phi_{c,u}^{(n)}$, giving
\begin{equation}
  \mathcal W_\ell \delta \Phi_c^{(n)}
  =2f \delta \Phi_{c,ur}^{(n)}
   -ff_{,r} \delta \Phi_{c,r}^{(n)}
   -f^2 \delta \Phi_{c,rr}^{(n)}
   +V_\ell^Z  \delta \Phi_c^{(n)}.
  \label{eq:reg-retarded-operator}
\end{equation}
Radial derivatives in this expression hold $u$ fixed.

For the unregularized second and third order sources considered here, the large-radius expansion at fixed $u$ takes the form
\begin{equation}
  \mathcal S_c
  =A_c(u)r+B_c(u)+\frac{C_c(u)}r+O(r^{-2}).
  \label{eq:reg-source-asymptotics}
\end{equation}
We suppress the perturbative-order label in this
expansion and in the counterterm coefficients below.
For each channel, we take
\begin{equation}
  \delta \Phi_c
  =a_c(u)r^2+b_c(u)r+d_c(u)\log \left(\frac{r}{M} \right)
   +k_c(u)\frac{\log \left(\frac{r}{M}\right)}r.
  \label{eq:reg-four-counter}
\end{equation}
The coefficients are determined from that channel's own $A_c$, $B_c$, and $C_c$, rather than from the total source alone.
The Zerilli potential has the expansion
$ V_\ell^Z =\lambda \cdot r^{-2}
+v_{3,\ell}\cdot r^{-3}+O(r^{-4})$,
$v_{3,\ell} =-2M\lambda-6M-24M/(\lambda-2)$.
Substitution of Eq.~\eqref{eq:reg-four-counter}
into Eq.~\eqref{eq:reg-retarded-operator}, followed
by cancellation in \eqref{eq:reg-outer-definition} of the $r$, $r^0$, and $r^{-1}$
terms in $\mathcal S_c^{(n),\mathrm{reg}}$, gives
\begin{align}
  4a_c'
  &=-\epsilon_n A_c,
  \\
  2b_c'
  &=-\epsilon_n B_c-(\lambda-2)a_c+8Ma_c',
  \\
  2d_c'
  &=-\epsilon_n C_c-(v_{3,\ell}+4M)a_c
    -\lambda b_c+4Mb_c',
  \\
  k_c'
  &=\frac{\lambda}{2}d_c.
  \label{eq:reg-four-history}
\end{align}
Primes denote $d/du$. The integration constants are fixed by the initial conditions.
Since $\chi=1$ in the asymptotic region, these cancellations give
$\mathcal S_c^{(n),\mathrm{reg}}=O(r^{-2})$
at fixed $u$ for the stated source expansion. We cancel the large-radius terms algebraically before numerical evaluation to avoid loss of precision.

\subsection{Asymptotic expansion of the source}
\label{subsec:asymptotic-source-expansion}

We determine the coefficients in
Eq.~\eqref{eq:reg-source-asymptotics} by expanding
the lower-order fields at fixed retarded time $u=t-x$.
For each first-order input mode, suppressing its
$(\ell,m)$ labels, we write
\begin{equation}
  \Psi_c^{(1)}(u,r)
  \sim\sum_{p\geq0}\frac{\psi_{c,p}(u)}{r^p},
  \qquad c\in\{\mathrm{tot},D,Q\}.
  \label{eq:first-order-asymptotic-expansion}
\end{equation}
The leading total coefficient
$\psi_{\mathrm{tot},0}$ is obtained from the evolved
master variable at future null infinity.
Since the Gaussian matter source decays faster than
any inverse power of $r$ in the far zone, the
algebraic expansion of the total field satisfies
the homogeneous Zerilli equation.
Substituting
Eq.~\eqref{eq:first-order-asymptotic-expansion}
into this equation gives
\begin{align}
  2\psi_{\mathrm{tot},1}'
  &=\lambda\psi_{\mathrm{tot},0},
  \\
  4\psi_{\mathrm{tot},2}'
  &=(\lambda-2)\psi_{\mathrm{tot},1}
    +4M\psi_{\mathrm{tot},1}'
    +v_{3,\ell}\psi_{\mathrm{tot},0}.
  \label{eq:outgoing-coefficient-relations}
\end{align}
Each subsequent power of $1/r$ determines the
derivative of the next coefficient from coefficients
already obtained.
We therefore calculate the higher coefficients by
successive time integrations.

We calculate the direct part coefficients from the restricted Green-function integral defining $D$. For an observer in the far exterior and a fixed
source position $y>0$, its integration interval
is $u-y<t'<u+y$.
Within this interval, we expand the retarded Green function as
\begin{equation}
  G_{\mathrm{ret}}(x+\Delta;x,y)
  \sim\sum_{p\geq0}
       \frac{g_{\ell,p}(\Delta,y)}{r^p},
  \qquad \Delta=u-t'.
\end{equation}
The leading coefficient $g_{\ell,0}$ is obtained
from the retarded Green-function waveform at
future null infinity.
The higher coefficients satisfy the same relations as the coefficients of the total master variable in
Eq.~\eqref{eq:outgoing-coefficient-relations}, with $\psi_{\mathrm{tot},p}(u)$ replaced by $g_{\ell,p}(\Delta,y)$ and $u$ by $\Delta$, holding $y$ fixed.
The integration constants are fixed at the direct wavefront, $t-t'=x-y$, which corresponds to $\Delta=-y$ for $x>y>0$.
With the normalization in \eqref{eq:greens-function-normalization}, the retarded Green
function vanishes before arrival and approaches
$1/2$ at the wavefront from inside the light cone.
Its expansion therefore satisfies $g_{\ell,0}(-y,y)=\frac12$ and $g_{\ell,p}(-y,y)=0$ when $p\geq1$.
We integrate the coefficient equations from
$\Delta=-y$ with these initial values.
For example,
\begin{equation}
  g_{\ell,1}(\Delta,y)
  =\frac{\lambda}{2}
    \int_{-y}^{\Delta}g_{\ell,0}(s,y)\,ds.
\end{equation}

Integrating the kernel coefficients against the first-order source gives
\begin{equation}
  \psi_{D,p}(u)
  =\int_0^\infty dy
    \int_{u-y}^{u+y}dt'\,
    g_{\ell,p}(u-t',y)S_{\ell m}(t',y).
  \label{eq:direct-asymptotic-coefficients}
\end{equation}
The source includes the circular past and its smooth transition to the plunge.
When differentiating the direct integral with respect to $u$, we retain the terms generated by its time-dependent integration limits, $t'=u-y$ and $t'=u+y$.
These endpoint terms enter the relations for the
direct part field coefficients, so the homogeneous relations in
Eq.~\eqref{eq:outgoing-coefficient-relations}
cannot be applied directly to $\psi_{D,p}$.
We obtain the coefficients of the $Q$ part and their derivatives from
\begin{equation}
  \psi_{Q,p}
  =\psi_{\mathrm{tot},p}-\psi_{D,p}.
\end{equation}
The endpoint contributions consequently enter
the $D$ and $Q$ relations with opposite signs.

From the asymptotic coefficients of the lower-order fields entering each coupling channel $c$, we
calculate the corresponding source coefficients
$A_c$, $B_c$, and $C_c$ in
Eq.~\eqref{eq:reg-source-asymptotics}.
These multiply $r$, $r^0$, and $r^{-1}$, respectively.
To obtain them, we substitute the field expansions
into the sourced metric reconstruction, construct
the nonlinear geometric source, perform the angular
projections, and apply the scalar source operator.
We then combine all contributions within each
channel and collect the radial powers algebraically,
without fitting source values at large finite radii.

\subsection{Switching off regularization in channels containing $D$}
\label{subsec:switch-off-regularization}

This subsection explains why we gradually switch off
the separate regularization of channels containing $D$ after the
source crosses $x_p=0$, and how we transfer the corresponding
contributions to the channels containing only $Q$ without changing
the total waveform.

In the decomposition of Sec.~\ref{subsec:sm-gf-decomposition},
the direct part of the Green function vanishes when the source
and observer lie on opposite sides of $x=0$.
In the point-particle limit, the direct part of the field vanishes
in the outer region $x>0$
once the last direct part signal
emitted before the particle crosses $x=0$ has passed.
The quadratic geometric source then reduces to $QQ$ at second order and to $QQQ$ for the pure cubic contribution from
$-G_{\mu\nu}^{(3)}[h^{(1)},h^{(1)},h^{(1)}]$.

Once the outer source terms containing $D$ vanish, these channels no longer require separate outer regularization.
Their counterterm coefficients can nevertheless continue to evolve.
The time integrals of the earlier source can remain nonzero and continue to drive the coefficient equations.
Keeping the corresponding counterterms in those channels can produce spurious late-time growth or offsets in their waveforms.

For a Gaussian cloud, we switch off this part of the
regularization gradually, on a time scale set by the cloud
width and its motion through the crossing.
Here, switching off the D related channels means removing the relevant counterterm contribution from a channel containing $D$ and
transferring it, together with its associated strain contribution,
to a channel containing only $Q$.
We keep the counterterms needed to regularize the outer
source terms that survive the crossing.

The field redefinition in Sec.~\ref{subsec:outer-field-redefinition}, when fully undone,
does not change the waveform of a fixed channel.
Here we also change which channel contains the corresponding finite contribution to the strain.
The same contribution is subtracted from one channel and added to another, so the total waveform remains unchanged.

For the quadratic geometric source, let
$i\in\{DD,DQ+QD\}$ and $c_Q=QQ$.
For the pure cubic source, let
$i\in\{DDD,DDQ,DQQ\}$ and $c_Q=QQQ$, with all permutations included as defined in
Sec.~\ref{subsec:outer-field-redefinition}.
We suppress the perturbative-order label below.
Let $\Delta\delta\Phi_i$ be the part of the counterterm that we switch off in a channel $i$ containing $D$.
We add this part to the counterterm in the channel $c_Q$ containing only $Q$.
The counterterm affects both the source in the regularized wave equation and the finite correction used to extract
the strain. We denote by $\Delta H_i$ the strain generated by the transferred source term plus the corresponding finite correction.
Writing $O$ and $N$ for the original and modified channels, we obtain
\begin{align}
   \delta\Phi_{N,i}
   =\delta\Phi_{O,i}-\Delta\delta\Phi_i,
 &\qquad
\delta\Phi_{N,c_Q}=\delta\Phi_{O,c_Q}+\sum_i\Delta\delta\Phi_i,
 \label{eq:counterterm-channel-transfer}\\
   H_{N,i}=H_{O,i}-\Delta H_i,
 &\qquad
   H_{N,c_Q}=H_{O,c_Q}+\sum_i\Delta H_i.
 \label{eq:waveform-channel-transfer}
\end{align}

We use a smooth switch $s(u)$ that rises from zero to one
around the time the cloud center crosses $x=0$.
The smooth switch is included in
$\Delta\delta\Phi_i$ and in the corresponding strain
contribution $\Delta H_i$.
Both vanish before the transfer begins.
All terms generated by differentiating the switch are
retained in the evolution and waveform extraction.
The initial and boundary data are treated consistently.
The independently computed total waveform is not changed.

For the third-order mixed contribution from
$-2G_{\mu\nu}^{(2)}[h^{(1)},h^{(2)}]$,
we label the six channels by $a\times b$, where $a\in\{DD,DQ+QD,QQ\}$ labels the source channel of the second-order metric, and $b\in\{D,Q\}$ labels the first-order metric factor.
The second-order fields sourced by $DD$ and $DQ+QD$
can persist in the outer region after the direct part of the first-order field has passed.
The mixed terms therefore require two
separate transitions.

Near the crossing, we gradually
transfer the strain contribution associated with the counterterms
in each $a\times D$ channel
to the corresponding $a\times Q$ channel.
A second, broader switch moves the combined contributions
of the $DD$ and $DQ+QD$ pairs from their respective
$a\times Q$ channels to $QQ\times Q$.
Both transitions include the propagated
contribution and the finite correction used to extract
the strain.
The equal subtractions and additions preserve the sum of
the channels within each contribution.

The reason for switching off the separate regularization
of channels containing $D$ is the change in support of the
direct part of the Green function.
The same argument applies in the point-particle limit.
In the Gaussian cloud model, the finite cloud width sets
the time scale of the smooth switch $s(u)$.
A point-particle calculation with a sharp switch would
have to account for the distributional terms generated
at the retarded time of the $x=0$ crossing.
For a distributional treatment of second-order
point-particle sources, see
Ref.~\cite{musaeus2026pointparticlesgeneralrelativity}.

%%%%%%%%%%%%%%%%%%%
%%%%%%%%%%%%%%%%%%%
%%%%%%%%%%%%%%%%%%%
%%%%%%%%%%%%%%%%%%%

\section{Waveform Extraction at Future Null Infinity}
\label{sec:waveform-extraction-at-future-null-infinity}

Future null infinity is approached by taking $r\to\infty$
at fixed retarded time $u=t-x$.
We consider even-parity modes with $\ell\geq2$ and use the
Martel--Poisson conventions~\cite{MartelPoisson}.
We first collect the conventions shared by the three perturbative orders.

We use the perturbative convention of Eq.~(1) of the Letter,
truncated at third order:
\begin{equation}
  g_{\mu\nu}
  =g_{\mu\nu}^{(0)}
   +\sum_{n=1}^{3}\eta^n h_{\mu\nu}^{(n)}
   +O(\eta^4).
\end{equation}
The perturbations $h_{\mu\nu}^{(n)}$ are the coefficients of $\eta^n$, with no factorial factors.
We write $\bar g_{\mu\nu}=g_{\mu\nu}^{(0)}$ for the Schwarzschild background metric.
The tensor-harmonic normalization is
$Y_{\theta\theta}^{\ell m}
-\frac{i}{\sin\theta}Y_{\theta\phi}^{\ell m}
=\mathcal C_\ell\,{}_{-2}Y_{\ell m}$
with
$\mathcal C_\ell=\frac12\sqrt{\frac{(\ell+2)!}{(\ell-2)!}}$.
To avoid crowded superscripts, we place the mode labels
$(\ell,m)$ in subscripts on the metric amplitudes below,
without changing their definitions or normalization in
Eq.~\eqref{eq:GAB-projection}.

For waveform extraction, we transform the reconstructed metric
near future null infinity to an asymptotically flat radiation
gauge, denoted by $\mathrm{AF}$.
At first and second order, we choose this gauge so that
$h_{tt}^{(n),\mathrm{AF}}
=h_{tx}^{(n),\mathrm{AF}}
=j_t^{(n),\mathrm{AF}}=0$.
%{\color{red}
%The remaining asymptotic conditions and the %third-order finite-part prescription are %specified below.
%}
Whenever the transformed metric
in this gauge admits the radiative expansion
\begin{equation}
  G_{\ell m}^{(n),\mathrm{AF}}
  =\frac{\Gamma_{\ell m}^{(n)}(u)}{r}
   +O(r^{-2}),
\end{equation}
the corresponding strain variable is
\begin{equation}
  H_{\ell m}^{(n)}(u)
  =\mathcal C_\ell\,\Gamma_{\ell m}^{(n)}(u).
  \label{strain-news-from-gamma}
\end{equation}
Here $H_{\ell m}^{(n)}$ multiplies
${}_{-2}Y_{\ell m}/r$ in $h_+-ih_\times$.
The transformation is required only in the asymptotic region. The local metric used to construct nonlinear sources remains
in Regge--Wheeler gauge.

Let $\mathsf X$ denote the target gauge and
$\Xi^{(n),\mathsf X}$ the order-$n$ vector fields generating the transformation from Regge--Wheeler gauge to $\mathsf X$.
Writing $\mathcal L_{\Xi}$ for the Lie derivative along $\Xi$,
we adopt the convention
\cite{Bruni_1997}
\begin{equation}
  g^{\mathsf X}
  =\exp\!\left[
      -\sum_{n=1}^{3}\eta^n\mathcal L_n^{\mathsf X}
    \right]g^{\mathrm{RW}}
   +O(\eta^4),
  \qquad
  \mathcal L_n^{\mathsf X}
  :=\frac{1}{n!}\mathcal L_{\Xi^{(n),\mathsf X}}.
  \label{eq:common-gauge-convention}
\end{equation}
The conditions defining the target gauge $\mathsf X$ are
specified below for each perturbative order.
We suppress the gauge label when no ambiguity arises.
We use \emph{gauge} for coordinate conditions,
\emph{Bondi frame} for the asymptotic inertial reference,
and \emph{tetrad} for an orthonormal basis.

For each even-parity mode, we expand the covariant components
of the generator, defined using the background metric
$\bar g_{\mu\nu}$, as
\begin{equation}
  \Xi_a^{(n)}=\xi_a^{(n)}Y_{\ell m},
  \qquad
  \Xi_A^{(n)}=\xi^{(n)}Y_A^{\ell m}.
\end{equation}
We denote by $\Delta h_{\mu\nu}^{(n)}$ the correction built from lower-order metric perturbations and gauge generators.
Expanding Eq.~\eqref{eq:common-gauge-convention} gives
\begin{equation}
  h^{(n),\mathsf X}
  =h^{(n),\mathrm{RW}}
   -\mathcal L_n\bar g+\Delta h^{(n)},
  \label{eq:common-order-gauge-transformation}
\end{equation}
with
\begin{align}
  \Delta h^{(1)}&=0,
  \\
  \Delta h^{(2)}
  &=\frac12\mathcal L_1^2\bar g
    -\mathcal L_1h^{(1),\mathrm{RW}},
  \label{eq:quadratic-gauge-metric}
  \\
  \Delta h^{(3)}
  &=-\mathcal L_1h^{(2),\mathrm{RW}}
    -\mathcal L_2h^{(1),\mathrm{RW}}
    +\frac12\mathcal L_1^2h^{(1),\mathrm{RW}}
    \nonumber\\
  &\quad
    +\frac12
      \left(
        \mathcal L_1\mathcal L_2
        +\mathcal L_2\mathcal L_1
      \right)\bar g
    -\frac16\mathcal L_1^3\bar g.
  \label{eq:third-order-lower-gauge}
\end{align}
%\neev{[NK: Are $\Delta h^{(i)}$ defined?]}
Using the harmonic decomposition introduced in Eqs.~\eqref{eq:decomposition-hab}--\eqref{eq:hAB},
we define the mode amplitudes of the correction tensor $\Delta h_{\mu\nu}^{(n)}$ by
$\Delta h_{ab}^{(n)}:=k_{ab}^{\ell m}[\Delta h^{(n)}]$,
$\Delta j_a^{(n)}:=j_{a,\ell m}[\Delta h^{(n)}]$,
$\Delta K^{(n)}:=K_{\ell m}[\Delta h^{(n)}]$, and
$\Delta G^{(n)}:=G_{\ell m}[\Delta h^{(n)}]$,
using the projections defined in
Eqs.~\eqref{eq:ab-projection}--\eqref{eq:GAB-projection}.
Here the mode labels $(\ell,m)$ are suppressed on the left-hand sides.
The metric mode amplitudes then transform as
\begin{align}
  h_{ab}^{(n),\mathsf X}
  &=h_{ab}^{(n),\mathrm{RW}}
    -\frac{2}{n!}\nabla_{(a}\xi_{b)}^{(n)}
    +\Delta h_{ab}^{(n)},
  \\
  j_a^{(n),\mathsf X}
  &=-\frac{1}{n!}
    \left(
      \xi_a^{(n)}+\partial_a\xi^{(n)}
      -\frac{2\,\partial_a r}{r}\xi^{(n)}
    \right)
    +\Delta j_a^{(n)},
  \\
  K^{(n),\mathsf X}
  &=K^{(n),\mathrm{RW}}
    +\frac{\lambda}{n!r^2}\xi^{(n)}
    -\frac{2}{n!r}\xi_x^{(n)}
    +\Delta K^{(n)},
  \\
  G^{(n),\mathsf X}
  &=-\frac{2}{n!r^2}\xi^{(n)}
    +\Delta G^{(n)}.
  \label{eq:common-harmonic-gauge-transformation}
\end{align}
Here $\nabla_a$ is the covariant derivative associated with
$f(-dt^2+dx^2)$, and parentheses denote symmetrization with
weight $1/2$.
These expressions use covariant $(t,x)$ components and assume
Regge--Wheeler gauge for the untransformed metric at each order.

At first and second order, we fix the temporal components of
the AF metric by imposing
\begin{equation}
  h_{tt}^{(n),\mathrm{AF}}
  =h_{tx}^{(n),\mathrm{AF}}
  =j_t^{(n),\mathrm{AF}}=0,
  \qquad n=1,2.
  \label{eq:af-temporal-gauge}
\end{equation}
These are gauge choices, rather than necessary conditions for
asymptotic flatness.
The stronger vacuum falloffs used below at first order are
not imposed separately on the nonlinear terms at higher orders.
We use a common notation for the time primitives appearing
in the extraction formulas:
\begin{equation}
  \mathcal I_\circ[F](u)
  :=I_{\circ,F}(u_0)+\int_{u_0}^{u}F(v)\,dv.
  \label{eq:common-history-primitive}
\end{equation}
The integration constants $I_{\circ,F}(u_0)$ in the time integrals
are fixed by the circular-orbit initial data.

\subsubsection{First-order waveform extraction}

For the outgoing first-order vacuum field, we adopt the
radiative asymptotics of Ref.~\cite{MartelPoisson}
in the temporal gauge of
Eq.~\eqref{eq:af-temporal-gauge}
\footnote{
The temporal gauge conditions in Eq.~\eqref{eq:af-temporal-gauge} coincide with the radiation-gauge conditions in Eq.~(6.2) of Ref.~\cite{MartelPoisson}.
For the outgoing vacuum solution with radiative asymptotics, its Eq.~(6.3) gives
$h_{rr}=-\lambda r^{-3}\int^u a(v)\,dv+O(r^{-4})$, where $a(u)$ is the time-dependent radiative function.
The $r^{-1}$ and $r^{-2}$ coefficients therefore vanish identically as functions of $u$, rather than only at an initial time.
Equations~(6.4)--(6.6) similarly give
$j_r=O(r^{-1})$, $K=O(r^{-3})$, and $G=O(r^{-1})$.
Since $h_{xx}=f^2h_{rr}$ and $j_x=fj_r$ in this gauge, the same radial orders hold in $(t,x)$ coordinates.
The remaining gauge freedom must be fixed consistently with this asymptotic solution and the circular-orbit initial data.}:
\begin{align}
  h_{xx}^{(1),\mathrm{AF}}
  &=O(r^{-3}),
  \label{eq:af-falloffs-1}\\
  j_x^{(1),\mathrm{AF}}
  &=O(r^{-1}),
  \label{eq:af-falloffs-2}\\
  K^{(1),\mathrm{AF}}
  &=O(r^{-3}),
  \label{eq:af-falloffs-3}\\
  G^{(1),\mathrm{AF}}
  &=O(r^{-1}).
  \label{eq:af-falloffs-4}
\end{align}

In the corresponding orthonormal tetrad, only the angular
trace-free part contributes at order $1/r$.
The leading gravitational-wave strain is therefore determined
by $G_{\ell m}^{(1),\mathrm{AF}}$.

The conditions in Eq.~\eqref{eq:af-temporal-gauge} require
\begin{align}
  h_{tt}^{(1),\mathrm{AF}}
  &=h_{tt}^{(1)}
    -2\partial_t\xi_t^{(1)}
    +\frac{2M}{r^2}\xi_x^{(1)}=0,
  \label{eq:af-generator-equations-1}
  \\
  h_{tx}^{(1),\mathrm{AF}}
  &=h_{tx}^{(1)}
    -\partial_t\xi_x^{(1)}
    -\partial_x\xi_t^{(1)}
    +\frac{2M}{r^2}\xi_t^{(1)}=0,
  \label{eq:af-generator-equations-2}
  \\
  j_t^{(1),\mathrm{AF}}
  &=-\xi_t^{(1)}-\partial_t\xi^{(1)}=0.
  \label{eq:af-generator-equations-3}
\end{align}
We solve these equations asymptotically so that the transformed metric perturbation satisfies Eqs.~\eqref{eq:af-falloffs-1}--\eqref{eq:af-falloffs-4}.
The integration constants are fixed by the circular-orbit initial data expressed in the same gauge.

To exhibit the terms relevant to the leading waveform, define
\begin{equation}
  P_{\ell m}(u)
  :=\lim_{x\to+\infty}
    \Psi_{\ell m,\mathrm{tot}}^{(1)}(u+x,x).
\end{equation}
The following vacuum expansion refers to the total first-order field.
Writing $P=P_{\ell m}$, the outgoing master variable has
the expansion
\begin{equation}
  \Psi^{(1)}
  =P(u)+\frac{P_1(u)}{r}+O(r^{-2}).
\end{equation}
Since $V_\ell=\lambda/r^2+O(r^{-3})$, the leading vacuum
Zerilli equation gives $P_1'=\lambda P/2$, where a prime
denotes $d/du$.

The reconstruction formula then implies
$K^{(1),\mathrm{RW}}=-P'(u)+O(r^{-2})$.
Write the angular gauge function as
$\xi=rc_1(u)+c_0(u)+O(r^{-1})$.
The condition \eqref{eq:af-falloffs-2} gives
\begin{equation}
  \xi_x=rc_1'+c_0'+c_1+O(r^{-1}).
\end{equation}
Substitution into the transformation of $K^{(1)}$ yields
$K^{(1),\mathrm{AF}}
=-P'-2c_1'+(\mu c_1-2c_0')/r+O(r^{-2})$.
Eliminating the displayed terms determines
$c_1'=-P'/2$ and $c_0'=\mu c_1/2$.
With the integration constants fixed by the circular-orbit
initial data, the required generator begins as
\begin{align}
  \xi
  &=-\frac r2P
    -\frac{\mu}{4}\mathcal I_\circ[P]
    +O(r^{-1}),
  \label{eq:af-generator-leading-xi}
  \\
  \xi_t
  &=\frac r2P'+\frac{\mu}{4}P+O(r^{-1}),
  \\
  \xi_x
  &=-\frac r2P'-\frac{\lambda}{4}P+O(r^{-1}).
  \label{eq:af-generator-leading}
\end{align}
Further inverse powers of $r$ follow from the same
transformation equations.
The displayed terms already give
\begin{equation}
  G_{\ell m}^{(1),\mathrm{AF}}
  =\frac{P_{\ell m}(u)}{r}+O(r^{-2}).
  \label{eq:af-G-master}
\end{equation}
Then Eq.~\eqref{strain-news-from-gamma} gives
\begin{equation}
  H_{\ell m}^{(1)}(u)
  =\mathcal C_\ell P_{\ell m}(u).
  \label{eq:first-order-strain-extraction}
\end{equation}

We apply this linear extraction map to the prescribed
master-field decomposition
$\Psi_{\ell m,\mathrm{tot}}^{(1)}
=\Psi_{\ell m,D}^{(1)}+\Psi_{\ell m,Q}^{(1)}$.
The associated channel waveforms are
\begin{equation}
  H_{\ell m,c}^{(1)}(u)
  =\mathcal C_\ell
    \lim_{x\to+\infty}
      \Psi_{\ell m,c}^{(1)}(u+x,x),
\end{equation}
where $c\in\{\mathrm{tot},D,Q\}$ with
$H_{\ell m,\mathrm{tot}}^{(1)}
=H_{\ell m,D}^{(1)}+H_{\ell m,Q}^{(1)}$.

\subsubsection{Second-order waveform extraction}

At second order, waveform extraction also contains
quadratic contributions from the first-order gauge
transformation.
These are collected in $\Delta h^{(2)}$ in
Eq.~\eqref{eq:quadratic-gauge-metric}. The second-order amplitudes follow from
Eq.~\eqref{eq:common-harmonic-gauge-transformation} with $n=2$.

For the coupling of two even-parity input modes
$\alpha=(\ell_\alpha,m_\alpha)$ and
$\beta=(\ell_\beta,m_\beta)$ to an even-parity output mode $(\ell,m)$, as considered here, the angular selection rules require \cite{PhysRevD.74.044039}
\begin{equation}
    |\ell_\alpha-\ell_\beta| \leq\ell\leq\ell_\alpha+\ell_\beta, 
    \qquad
    m=m_\alpha+m_\beta,
\end{equation}
with $\ell_\alpha+\ell_\beta+\ell$ even.

We impose the gauge conditions
in Eq.~\eqref{eq:af-temporal-gauge} with $n=2$.
These determine the asymptotic generator together with
the radiative boundary conditions and the
circular-orbit initial data.
The remaining asymptotic metric coefficients follow from the sourced second-order equations.
They must include the quadratic first-order
contributions; the homogeneous first-order vacuum
falloffs cannot simply be imposed on each second-order term separately.

The second-order strain mode is
\begin{equation}
  H_{\ell m}^{(2)}
  =\mathcal C_\ell
    \lim_{r\to\infty}
      \left[
        -\frac{\xi_{\ell m}^{(2)}}r
        +r\,\Delta G_{\ell m}^{(2)}
      \right]_{t=u+x}.
  \label{eq:second-order-metric-strain}
\end{equation}
Thus both the second-order generator and the quadratic
first-order gauge contribution enter the observed
waveform.

To relate this metric expression to the evolved variable, let
$\Pi_{\ell m}$ denote the raw second-order master obtained by applying
the same linear Moncrief map as in Eq.~\eqref{eq:zerilli-moncrief-map}
to the second-order Regge--Wheeler metric:
\begin{equation}
  \Pi_{\ell m}
  =\frac{2r}{\lambda}
    \left[
      K_{\ell m}^{(2),\mathrm{RW}}
      +\frac{2}{\Lambda}
        \left(
          h_{xx,\ell m}^{(2),\mathrm{RW}}
          -r\,\partial_xK_{\ell m}^{(2),\mathrm{RW}}
        \right)
    \right].
\end{equation}
Unlike the first-order master, this raw second-order
quantity alone is not invariant under the full
transformation involving $\Xi^{(1)\mu}$.

The requirement that $p_{\ell m}$ regularize the total source does not uniquely determine its form. Different choices give the same reconstructed waveform when the field redefinitions and their inverses are treated consistently. For convenience, for the $(2,2)\times(2,2)\to(4,4)$ coupling we adopt the Nakano--Ioka subtraction~\cite{NakanoIoka}, expressed in our sourced master-variable convention:
\begin{equation}
  p_{44}
  =\frac{r^2F_{tx}^{(2),44}}{5(18+6M/r)}
  +\frac{\sqrt{70}}{126\sqrt{\pi}}\,
   r\,\partial_x\Psi_{22}^{(1)}
   \partial_t\partial_x\Psi_{22}^{(1)}.
  \label{eq:quadratic-counterterm}
\end{equation}
The first term arises when expressing the sourced derivative master in terms of $\partial_t\Pi_{44}$.
The second term is the quadratic subtraction introduced in Eq.~(6.3) of Ref.~\cite{NakanoIoka}.

For the total geometric response considered here, subtracting $p_{\ell m}$ is sufficient to regularize the source at infinity, so no additional outer counterterm is needed.
For individual channels, however, terms that cancel in the total source can remain divergent.
These require the additional outer field redefinition constructed in Sec.~\ref{subsec:outer-field-redefinition}.
Suppressing the channel label, the evolved regularized variable is
\begin{equation}
  \Phi_{\ell m}^{(2),\mathrm{reg}}
  =\partial_t\Pi_{\ell m}-p_{\ell m}+q_{\ell m}.
  \label{eq:second-order-regularized-variable}
\end{equation}
Here $q_{\ell m}:=\chi\,\delta\Phi_{\ell m}^{(2)}$ includes the radial window $\chi$, consistent with $\epsilon_2=1$.
For the total response, $q_{\ell m,\mathrm{tot}}=0$.
Recovering the raw master and extracting the waveform require undoing the subtraction of $p_{\ell m}$ and, for the individual channels, the addition of $q_{\ell m}$.

Define the finite-radius metric correction
\begin{equation}
  \mathcal B_{\ell m}
  :=-\frac{\xi_{\ell m}^{(2)}}r
    +r\,\Delta G_{\ell m}^{(2)}
    -\Pi_{\ell m}.
\end{equation}
Equations~\eqref{eq:common-harmonic-gauge-transformation}
and~\eqref{eq:second-order-regularized-variable}
then imply the identity
\begin{equation}
  \partial_t\!\left(rG_{\ell m}^{(2),\mathrm{AF}}\right)
  =\Phi_{\ell m}^{\mathrm{reg}}
   +p_{\ell m}-q_{\ell m}
   +\partial_t\mathcal B_{\ell m}.
\end{equation}
The finite correction to the time derivatives of the strain variable is consequently
\begin{equation}
  C_{\ell m}^{\mathrm{fin}}(u)
  :=\lim_{r\to\infty}
    \left[
      p_{\ell m}-q_{\ell m}
      +\partial_t\mathcal B_{\ell m}
    \right]_{t=u+x}.
  \label{eq:general-finite-news-correction}
\end{equation}
The terms are combined before taking the limit.
This correction includes both the inverse field
redefinition and the nonlinear metric transformation.
For each retained coupling, it is evaluated from the
projected asymptotic coefficients.

Writing
$\Phi_{\ell m}^{\mathrm{reg},\mathscr I^+}(u)
=\lim_{r\to\infty}\Phi_{\ell m}^{\mathrm{reg}}(u+x,x)$,
we obtain
\begin{align}
  H_{\ell m}^{(2)}(u)
  =\mathcal C_\ell
    \left[
      \mathcal Y_{\ell m}(u)
      +Q_{\ell m}^{\mathrm{fin}}(u)
    \right],\label{eq:general-second-order-readout-H}
\end{align}
Using Eq.~\eqref{eq:common-history-primitive}, the two strain contributions are
\begin{equation}
  \mathcal Y_{\ell m}
  =\mathcal I_\circ[
      \Phi_{\ell m}^{\mathrm{reg},\mathscr I^+}],
  \qquad
  Q_{\ell m}^{\mathrm{fin}}
  =\mathcal I_\circ[C_{\ell m}^{\mathrm{fin}}].
\end{equation}
The calligraphic symbol $\mathcal Y_{\ell m}(u)$ distinguishes this time primitive from the scalar spherical harmonic.
The initial constants satisfy
\begin{equation}
  \mathcal Y_{\ell m}(u_0)
  +Q_{\ell m}^{\mathrm{fin}}(u_0)
  =\lim_{r\to\infty} rG_{\ell m}^{(2),\mathrm{AF}}(u_0,r).
\end{equation}

Expanding the quadratic source with
$h^{(1)}=h_D^{(1)}+h_Q^{(1)}$ gives the
$DD$, $DQ+QD$, and $QQ$ contributions.
For each source channel $c$, we evolve $\Phi_{\ell m,c}^{\mathrm{reg}}$ using the corresponding
$p_{\ell m,c}$ and $q_{\ell m,c}$ defined above.
The circular-orbit solution fixes the initial data and the integration constants of the time primitives.
We then obtain the strain $H_{\ell m,c}^{(2)}$ from Eq.~\eqref{eq:general-second-order-readout-H}, including the finite correction $Q_{\ell m,c}^{\mathrm{fin}}$ specified for that channel.

\subsubsection{Third-order waveform extraction}

To extract the third-order strain, we transform the
reconstructed metric perturbation from Regge--Wheeler
gauge to the radial gauge specified in Eq.~(S122),
using outgoing coordinates $(u,r,\theta,\phi)$.
\footnote{
In the radial gauge, successive radial integrations at fixed retarded time $u$ give particular solutions for the $u$ and angular components of the gauge vector, after which its radial component is determined algebraically (Eqs.~\eqref{eq:third-radial-primitives-1}--\eqref{eq:third-radial-primitives-3}).
The remaining time-dependent freedom is fixed by the asymptotic condition and the circular-orbit initial data
(Eq.~\eqref{eq:third-radial-time-function}).
This makes the calculation more transparent and helps track the lower-order nonlinear corrections and their asymptotic contributions, which is particularly useful
in these complicated higher-order perturbative calculations. We make this choice for convenience; it does not imply that the temporal gauge defined in Eq.~\eqref{eq:af-temporal-gauge} fails at third order.
At first and second order, we retain the temporal gauge used in earlier waveform-extraction calculations~\cite{MartelPoisson,NicasioGleiserPullin2000,LoustoNakano2009}.
}
We then extract the strain from the trace-free angular part of the transformed metric perturbation. We use Eq.~\eqref{eq:common-gauge-convention} with $\mathsf X=\mathrm{rad}$. The transformed metric is
\begin{equation}
  h^{(3),\mathrm{rad}}
  =h^{(3),\mathrm{RW}}+\Delta h^{(3)}-\mathcal L_3\bar g,
  \label{eq:third-order-gauge}
\end{equation}
with $\Delta h^{(3)}$ given by
Eq.~\eqref{eq:third-order-lower-gauge}. The first- and
second-order generators in $\Delta h^{(3)}$ are constructed
in the same radial gauge. The second-order generator splits
into a part $\Xi_{[2]}^{(2),\mathrm{rad}}$ linear in $h^{(2)}$ and a part $\Xi_{[11]}^{(2),\mathrm{rad}}$ quadratic in $h^{(1)}$,
\begin{equation}
  \Xi^{(2),\mathrm{rad}}
  =\Xi_{[2]}^{(2),\mathrm{rad}}
   +\Xi_{[11]}^{(2),\mathrm{rad}}.
\end{equation}
The lower-order radial generators are obtained recursively by applying
Eqs.~\eqref{eq:radial-gauge-conditions},
\eqref{eq:third-radial-primitives-1},\eqref{eq:third-radial-primitives-2},\eqref{eq:third-radial-primitives-3} and
\eqref{eq:third-radial-time-function} at $n=1,2$, with
\begin{align*}
  v_n^\mu&=\Xi^{(n),\mathrm{rad},\mu}/n!,\\
  \mathfrak h&=\mathfrak P_{\ell m}
      \big(h^{(n),\mathrm{RW}}+\Delta h^{(n),\mathrm{rad}}\big).
\end{align*}
Here $\Delta h^{(1),\mathrm{rad}}=0$ and
$\Delta h^{(2),\mathrm{rad}}$ follows from
Eq.~\eqref{eq:quadratic-gauge-metric} using the radial first-order
generator. The nonlinear gauge terms are evaluated before projection onto the output mode and the integration constants are determined from the circular-orbit initial data.

For the pure cubic contribution we keep terms trilinear in
$h^{(1)}$, including those containing
$\Xi_{[11]}^{(2),\mathrm{rad}}$. For the mixed contribution we
keep terms bilinear in $h^{(2)}$ and $h^{(1)}$, including those
containing $\Xi_{[2]}^{(2),\mathrm{rad}}$. The mixed calculation
uses the local second-order Regge--Wheeler metric reconstructed
from the second-order geometric source.

Before applying the third-order generator, we project the
metric perturbation onto the output mode,
\begin{equation}
  \mathfrak h_{\ell m}^{(3)}
  :=\mathfrak P_{\ell m}
    \left(h^{(3),\mathrm{RW}}+\Delta h^{(3)}\right).
  \label{eq:third-projected-metric}
\end{equation}
For a fixed mode we write $\mathfrak h$ for
$\mathfrak h_{\ell m}^{(3)}$ and $\mathfrak h^{\mathrm{rad}}$
for its value after applying the third-order generator.
In the equations below, $\mathfrak h_{rr}$ denotes the
coefficient of $Y_{\ell m}$ in the $rr$ component.

In outgoing coordinates, we write $\mathcal L_3=\mathcal L_v$ with
the third-order gauge vector
\begin{equation}
  v^\mu:=\frac{\Xi^{(3),\mathrm{rad},\mu}}{3!}
  =\left(V^uY_{\ell m},\,V^rY_{\ell m},\,
         V^{\mathrm{ang}}D^A Y_{\ell m}\right).
\end{equation}
We impose the radial gauge conditions
\begin{equation}
  \mathfrak h_{rr}^{\mathrm{rad}}=0,\qquad
  j_r[\mathfrak h^{\mathrm{rad}}]=0,\qquad
  K[\mathfrak h^{\mathrm{rad}}]=0.
\label{eq:radial-gauge-conditions}
\end{equation}

%\neev{[NK: This is very similar to bondi %gauge.
%The only difference is that in Bondi gauge, %the determinant
%condition would become of the form
%$K=F[h^{(1)},h^{(2)}]$ where $F$ is some %function you can
%get by perturbing the determinant condition.
%We should mention the similarity with Bondi %gauge.]}

The first two conditions make the radial coordinate lines
null and orthogonal to the spheres of constant $u$ and $r$.
These conditions are also imposed in Bondi--Sachs gauge~\cite{MadlerWinicour}.
Our third condition sets the angular trace of the third-order perturbation to zero, whereas Bondi--Sachs gauge fixes the area coordinate through
$\det(g_{AB}/r^2)=\det(\Omega_{AB})$.
The two angular conditions agree at first order.
At higher orders, the determinant condition instead relates the angular trace to products of lower-order metric perturbations.
%%%
%%
We fix the remaining time-dependent freedom below
using the $uA$ component.
Subtracting $\mathcal L_v\bar g$ following
Eq.~\eqref{eq:third-order-gauge} gives
\begin{align}
  \mathfrak h_{rr}^{\mathrm{rad}}
    &=\mathfrak h_{rr}+2\partial_r V^u,\\
  j_r[\mathfrak h^{\mathrm{rad}}]
    &=j_r[\mathfrak h]+V^u-r^2\partial_r V^{\mathrm{ang}},\\
  K[\mathfrak h^{\mathrm{rad}}]
    &=K[\mathfrak h]-2V^r/r+\lambda_\ell V^{\mathrm{ang}},\\
  G[\mathfrak h^{\mathrm{rad}}]
    &=G[\mathfrak h]-2V^{\mathrm{ang}}.
\end{align}
The three radial gauge conditions can be solved in
sequence. The \(rr\) condition determines \(\partial_r V^u\).
The \(rA\) condition then determines \(\partial_r V^{\mathrm{ang}}\),
and the angular trace condition determines \(V^r\) algebraically.
A particular solution is
\begin{align}
  \bar V^u(u,r)
    &=-\frac12\int^r \mathfrak h_{rr}(u,r')\,dr',
    \label{eq:third-radial-primitives-1}
    \\
  \bar V^{\mathrm{ang}}(u,r)
    &=\int^r
      \frac{j_r[\mathfrak h](u,r')+\bar V^u(u,r')}{r'^2}\,dr',
  \label{eq:third-radial-primitives-2}
      \\
  \bar V^r(u,r)
    &=\frac r2\left(K[\mathfrak h]
                    +\lambda_\ell\bar V^{\mathrm{ang}}\right).
  \label{eq:third-radial-primitives-3}
\end{align}
We integrate the asymptotic series term by term at
fixed \(u\), with zero additive constants in the barred radial primitives. 
We keep the angular coordinates fixed at infinity, which fixes the
additive function of \(u\) in \(V^{\mathrm{ang}}\). The remaining
freedom is an \(r\)-independent term \(V^u_0(u)\) in \(V^u\).
Adding it changes \(V^{\mathrm{ang}}\) and \(V^r\) as follows so that
all three radial gauge conditions still hold:
\begin{align}
  V^u &= \bar V^u+V^u_0(u),\\
  V^{\mathrm{ang}}
    &=\bar V^{\mathrm{ang}}-\frac{V^u_0(u)}r,\\
  V^r &=\frac r2\left(K[\mathfrak h]
                     +\lambda_\ell V^{\mathrm{ang}}\right).
\end{align}

We fix \(V^u_0(u)\) using the \(uA\) component.
In an inertial Bondi frame, \(g_{uA}=O(1)\) \cite{Handmer_2016, Flanagan_2017}. The coefficient of
\(D_A Y_{\ell m}\) in the transformed third-order \(uA\) component
is \(j_u[\mathfrak h^{\mathrm{rad}}]\), so its log-free term
proportional to \(r\) must vanish. Substituting the gauge-vector
components above gives
\begin{align}
  j_u[\mathfrak h^{\mathrm{rad}}]
    ={}&j_u[\mathfrak h]
       -r^2\partial_u\bar V^{\mathrm{ang}}
       +f\bar V^u+\bar V^r \nonumber\\
     &+r\partial_u V^u_0
       +\left(f-\frac{\lambda_\ell}{2}\right)V^u_0 .
\end{align}
The term \(r\partial_u V^u_0\) comes from
\(-r^2\partial_u(-V^u_0/r)\). The other contribution involving
\(V^u_0\) is \(O(1)\) because \(f=1-2M/r\). Thus
\(\partial_u V^u_0\) is precisely the change in the log-free
\(r\) coefficient of \(j_u[\mathfrak h^{\mathrm{rad}}]\).
Setting this coefficient to zero gives
\begin{equation}
  \partial_u V^u_0
  =-\left[
    j_u[\mathfrak h]-r^2\partial_u\bar V^{\mathrm{ang}}
    +f\bar V^u+\bar V^r
  \right]_{1,0}.
  \label{eq:third-radial-time-function}
\end{equation}
Here in the large-$r$ expansion at fixed retarded time $u=t-x$, we write $[F]_{p,q}$ for the coefficient of $r^p[\log(r/M)]^q$ in function $F(u,r)$.
We integrate Eq.~\eqref{eq:third-radial-time-function} in \(u\), fixing the initial value of \(V^u_0\) by matching to the circular-orbit initial condition.

We extract the log-free $1/r$ coefficient of the transformed
angular function $G$. In the notation of Sec.~S1, this
coefficient is
\begin{equation}
\begin{aligned}
  \mathfrak S_\ell[\mathfrak h]
    &=\big[rG[\mathfrak h^{\mathrm{rad}}]\big]_{0,0}\\
    &=\big[rG[\mathfrak h]-2r\bar V^{\mathrm{ang}}
            +2V^u_0\big]_{0,0}.
\end{aligned}
\label{eq:third-finite-functionals}
\end{equation}
The cubic contribution from $-G_{\mu\nu}^{(3)}[h^{(1)},h^{(1)},h^{(1)}]$ and the mixed
contribution from $-2G_{\mu\nu}^{(2)}[h^{(1)},h^{(2)}]$ can each contain a $\log(r/M)$ term in $rG$. The lower-order
field equations give equal and opposite logarithmic coefficients in
the same radial gauge. The logarithms therefore cancel in the sum. The constant terms in Eq.~\eqref{eq:third-finite-functionals} then add to give the finite part of the combined $rG$. When the combined $G$ has the usual $1/r$ falloff in a Bondi frame \cite{Bondi:1962px, Sachs:1962}, this coefficient gives the physical strain from the two sources after multiplication by $\mathcal C_\ell$.

The superscript ``$\mathrm{fin}$'' denotes the strain obtained from this coefficient in the specified radial gauge,
\begin{equation}
  H_{\ell m}^{(3),\mathrm{fin}}
    =\mathcal C_\ell\,\mathfrak S_\ell[\mathfrak h].
  \label{eq:third-metric-readout}
\end{equation}

The stress-energy tensor of the Gaussian cloud is only approximately conserved. The resulting conservation residual produces a pole proportional to $(r-2M)^{-1}$ in the third-order source, which drives spurious exponential growth in the late-time waveform. We write the pole as $a(v)/q$, where $v=t+r_*$ and $q=(r-2M)/(2M)$, and evolve the subtracted source
$S_{\rm sub}=S_{\rm orig}-a(v)(1-f^{{p_{\mathrm H}}})/q$,
with $f=q/(1+q)$.
Here $p_{\mathrm H}$ is a positive integer controlling the radial subtraction profile: the factor $1-f^{p_{\mathrm H}}$ approaches unity at the horizon and vanishes at infinity.
The total cubic waveforms obtained with
$p_{\mathrm H}=4$ and
$p_{\mathrm H}=5$ are indistinguishable, which supports this approximation for the cubic waveform.
We treat the subtraction as part of the Gaussian-cloud approximation, since it can be readily shown that no such diverging term  arises for a consistent point-particle source satisfying stress-energy conservation.
In a point-particle [44, 58] calculation, the near-horizon behavior must be derived from the distributional source.

\end{document}